\documentclass[3p,review]{elsarticle}

\journal{Journal of Non-Newtonian Fluid Mechanics}

\usepackage{amsmath,amsfonts,amssymb}

\usepackage{graphicx}
\usepackage[caption=false]{subfig} 
\usepackage{booktabs}
\usepackage{multirow}
\graphicspath{{figures/}}

\usepackage{algorithm}
\usepackage[noend]{algpseudocode}

\usepackage{xcolor}
\usepackage{lineno}
\modulolinenumbers[5]
\usepackage{float}
\usepackage{pgf}
\usepackage{dutchcal}

\usepackage{tikz}
\usetikzlibrary{arrows.meta}

\usepackage[bookmarks,colorlinks,breaklinks]{hyperref}
\hypersetup{colorlinks = true, allcolors = blue}
\usepackage[nameinlink,sort&compress]{cleveref} 

\graphicspath{{figures/}}

\makeatletter
\def\BState{\State\hskip-\ALG@thistlm}
\makeatother

\begin{document}

\title{Developing a novel fast computational model to predict squeeze cementing outcomes with multiple perforations}

\author[1]{Hossein Rahmani$^*$}\ead{hossein.rahmani@ubc.ca}
\author[1,2]{Ian A. Frigaard}

\cortext[cor1]{Corresponding author}

\affiliation[1]{organization={Department of Mathematics, University of British Columbia}, 
city={Vancouver, BC}, 
country={Canada}}
\affiliation[2]{organization={Department of Mechanical Engineering, University of British Columbia}, 
city={Vancouver, BC}, 
country={Canada}}

\date{\today}
\begin{abstract}
A novel and fast computational algorithm is developed to solve the shortest path problem, that is associated with predicting outcomes of squeeze cementing operations. This operation is widely used to mitigate CH$_4$/CO$_2$ leakage from different types of wells, which may occur during the lifespan or decommissioning of a well. After locating the source of leakage, the well casing is perforated using a perforation gun that typically generates multiple perforations in a helical pattern over a specific length of the well. A non-Newtonian cement slurry is then injected and, after filling the perforation holes, penetrates the micro-annuli formed around the well to block the leakage pathways. We show that cement penetration into the micro-annulus can be reduced to a geodesic problem, which is equivalent to the shortest path problem. We then develop the DW algorithm for single- and multi-perforation scenarios to predict the penetration of cement slurry into the micro-annuli and verify its predictions against those of a CFD-based model. Our analysis shows that increasing the number of perforations is highly effective in improving the likelihood of operational success, even when the cement injection pressure is relatively small. 
\end{abstract}

\maketitle

\section{Introduction}
\label{sec:intro}

Gas leakage from oil and gas wells represents a significant share of industrial greenhouse-gas (GHG) emissions. For Canada, the oil \& gas industry contributed 28\% of the 2021 National Inventory GHG Emissions. Fugitive sources were reported as 24Mt-CO$_2$eq (3.58\% of total), with approximately half from conventional oil and gas \cite{Environment2023}. This includes leakage directly from wells. Gas flows along the outside cemented casing and out  through the surface casing vents, which are left open. In most US jurisdictions, casing vents are closed, which results in gas migrating away from the well and to surface. In British Columbia (BC), approximately 28$\%$ of wells drilled between 2010 and 2018 were reported to exhibit leakage \cite{Trudel2019}, consistent with other documented occurrences \cite{Atherton2017,Wisen2020}. More generally, it has been suggested that on the order of 10$\%$ of wells may leak under prevailing construction practices \cite{Dusseault2014}. Although this may sound dramatic, leakage rates are typically heavily skewed towards lower levels, e.g.~$0.1-1~m^3/day$  {\color{black} in \cite{Trudel2023-Thesis}}, so that it is the less frequent super-leakers that are of major concern, rather than rates of incidence of leakage. Indeed, actual leakage rates are site-dependent: many oil wells may not emit gas, and there are also well-documented fields where leakage is endemic, {\color{black}e.g.~around Lloydminster \cite{ErnoSchmitz1996}}. 

\begin{figure*}
	\centering
	\includegraphics[width=0.8\hsize]{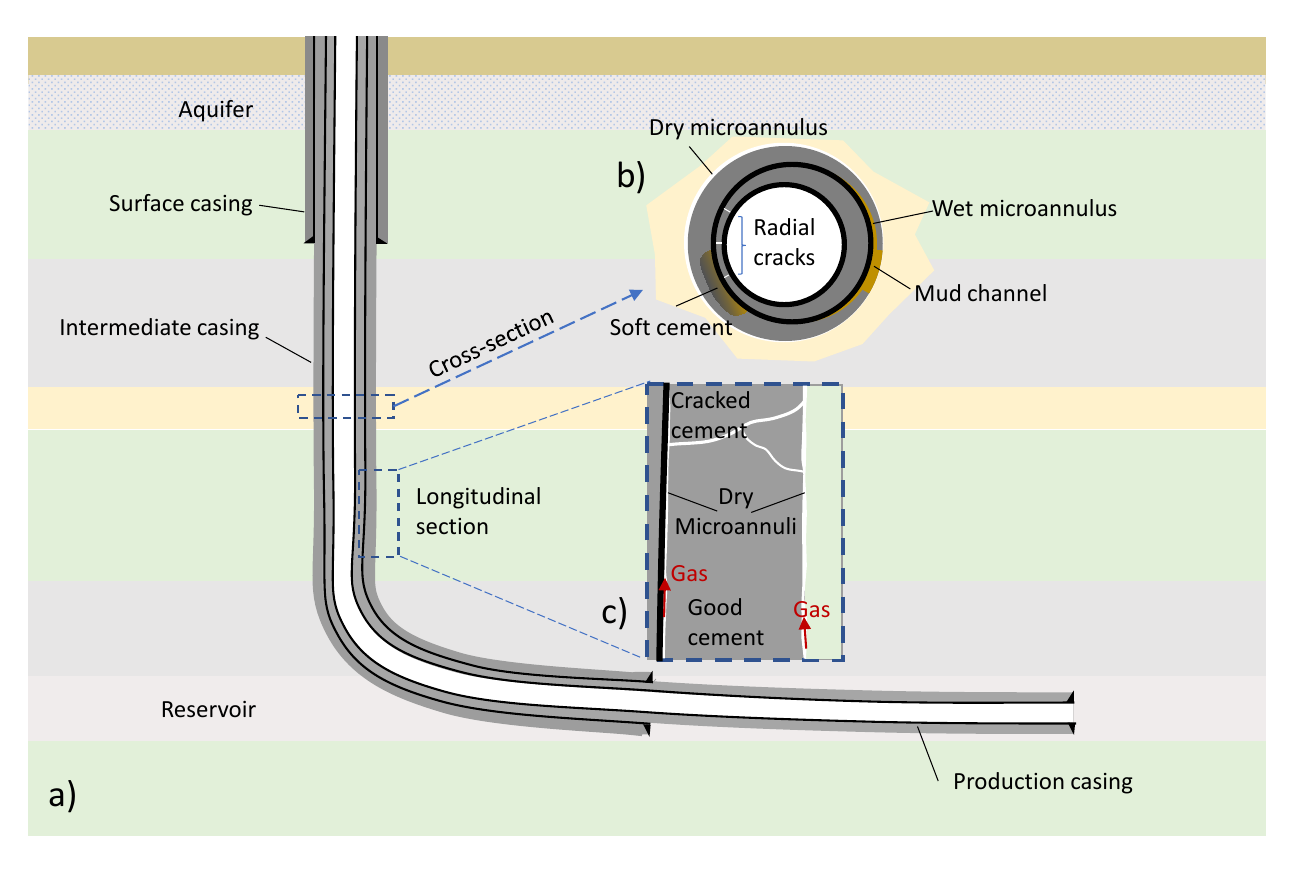}
	\caption{a) Schematic of a typical horizontal well. b) Potential defects in a horizontal cross-section: mud channels, wet and dry micro-annuli, radial cracking, contaminated/soft cement. c) Potential defects consdered in a longitudinal section: cracked cement, dry micro-annulus from shrinkage (outer interface) or debonding (inner interface).}
	\label{fig:schematic_well}
\end{figure*}

\Cref{fig:schematic_well}a shows a schematic of a typical well in BC, which might extend 1000-3000m in depth and 1000-3000m  horizontally. The final production casing is 10-15cm inner diameter. In order to reach surface, fugitive gas must travel from the source along the cemented well casings. The source need not be the production zone. The permeability of good cement is too low to account for observed leakage rates, so other integrity defects must be accountable. These are illustrated in  \Cref{fig:schematic_well}b \& c. First, and believed to be the main leakage pathway are dry micro-annuli, which may occur either on the casing or formation side of the cement layer, requiring both cement volume change and de-bonding (\Cref{fig:schematic_well}c). These vary azimuthally and also more slowly along the well \cite{Stormont2018}. Mean (micro-annular) gap widths $\sim 115\mu$m are consistent with leakage rates recorded from BC wells, reported {\color{black}in \cite{Trudel2023-Thesis}}. De-bonding is likely driven by different workover operations on the well.

Inner and outer micro-annuli may be connected via cracks in the cement, helping with longitudinal connectivity of leakage pathways. In particular, hoop stresses arise in the cement layer, due to annular eccentricity, felt more strongly on the narrow side of the annulus and leading to radial cracking (\Cref{fig:schematic_well}b); see e.g.~\cite{Rahmani2026}. Even in vertical wells, a degree of eccentricity is usual as the centralization deployed is often inadequate. Defects from the primary cementing operation may also persist and be important. Drilling mud may remain intact in the narrowest parts of the annulus (a mud channel), or is not be fully removed from the walls (wet microannulus), as well as variations in the filtercake on the formation side. Depending on the drilling mud, water may be extracted from these layers as the cement sets, leaving behind porous dried mud conduits. Rudimentary models {\color{black}in \cite{Trudel2023-Thesis}} suggest that these pathways may be just as important as dry micro-annuli for wells with higher leakage rates. 

Although generally the solid cement has low permeability, the placement process is dynamic: mud, preflushes and cement slurry disperse and mix, at least locally during primary cementing. Contaminated or soft cement may result, with higher permeability regions (\Cref{fig:schematic_well}b). There may also be segments of the well where the surrounding geology promotes excessive fluids loss, again affecting cement quality. Lastly, in long horizontal sections, buoyancy driven slumping in displacement flows and solids settling (slurry stability), may cause further integrity issues. In summary, actual causes of leakage on a specific well are various and may be a combination of those discussed above. Nevertheless, gas exiting the surface casing vents confirms a longitudinal pathway from source to surface.

Depending on measured leakage flow rates, remediation may be performed on an active producing wells, or may be left until the wells are suspended and finally ready for decommissioning. This is typically a financial decision influenced by regulatory constraints. Usually, excessive leakage needs immediate repair. In some jurisdictions now, carbon capture and storage (CCS) in depleted reservoirs requires the integrity of nearby wells. In most jurisdictions, repairs must be made at decommissioning in order to ensure long-term integrity of the well. 

This paper addresses repair of leaking wells by the squeeze cementing process, which is the prevailing remediation method for well leakage. Simplistically, a cement slurry is pumped down the well to a target depth and is forced through casing perforations into the formation and laterally, to invade and seal leakage pathways. Executing the operation effectively would, in principle, require carefully tuning of the injection of a viscous, non-Newtonian cement slurry into a complex network of leakage pathways while maintaining pressures low enough to avoid initiating new fractures (i.e.~called a low-pressure squeeze). In practice, any such optimization is infeasible because the relevant downhole geometry is poorly constrained, direct measurements are scarce and difficult to interpret. Difficulties in identifying gas source depth and poor understanding of how actual downhole flows link to surface controls, has made the process unpredictable. A review of 137 squeeze-cementing operations in \cite{Cowan2007} found that only 34$\%$ were successful on the first attempt, and the success rate remained below 60$\%$ even after repeated attempts. 

Recent efforts to improve effectiveness have recognised the underlying uncertainty and moved toward stochastic modeling: many plausible geometries are explored to obtain a probabilistic range of outcomes \cite{Izadi2023,Trudel2023,Izadi2024}. Aside from technique, there is a value in establishing a mindset that the operational outcomes for such processes will be probabilistic. This paper continues this process of modeling, but addresses two key bottlenecks. 

First, in Izadi et al.~\cite{Izadi2023} the key physical model involved simulating cement invasion into a micro-annulus geometry around one perforation. This high-fidelity, time-dependent physics-based simulation require up to 1 day to compute on a single CPU core. The expense scales dramatically when thousands of micro-annulus geometries and tens of operational scenarios are considered. This computational barrier makes conventional transient simulation impractical as part of a routine design and decision tool for squeeze cementing operations, motivating the alternative approach developed in this paper.

Secondly, part of the necessity of evaluating large numbers of micro-annulus geometries in \cite{Izadi2023} stems from geometric variation and part comes from using a single perforation to represent what is actually a flow between multiple perforations (50-200 being typical). Therefore, by addressing cement penetration around multiple perforations, each of which may have a different varying micro-annular geometry, we expect to reduce the number of realizations required to achieve representative distributions.

In this study, we develop a computationally efficient and fast algorithm to compute limiting pressure contour maps around perforations in a multi-perforation squeeze-cementing operation. The computed pressure contour maps are used to estimate cement-slurry filling patterns within the micro-annulus surrounding each perforation hole. This model can inform the pumping pressures required to ensure that leakage pathways are effectively sealed between perforations. The model is remarkably fast and can compute a multi-perforation scenario in a few seconds, while remaining reasonably accurate compared with physics-based transient penetration simulations.

The paper is organized as follows: In \Cref{sec:Squeeze}, the squeeze cementing operation is discussed in more detail. In \Cref{sec:equations}, we present the governing equations and the fast model algorithm. In \Cref{sec:results}, we present and discuss the results, followed by a summary in \Cref{sec:Sum}.   

\section{Squeeze cementing process and models}
\label{sec:Squeeze}

Squeeze cementing is the standard repair process used to mitigate well leakage. There are a number of stages prior to the actual pumping operation, which we outline below (\S \ref{sec:squeeze_process}), before giving an overview of the models developed previously to predict penetration.

\subsection{The squeeze cementing process}
\label{sec:squeeze_process}

\begin{figure}
	\centering
	\includegraphics[width=0.7\hsize]{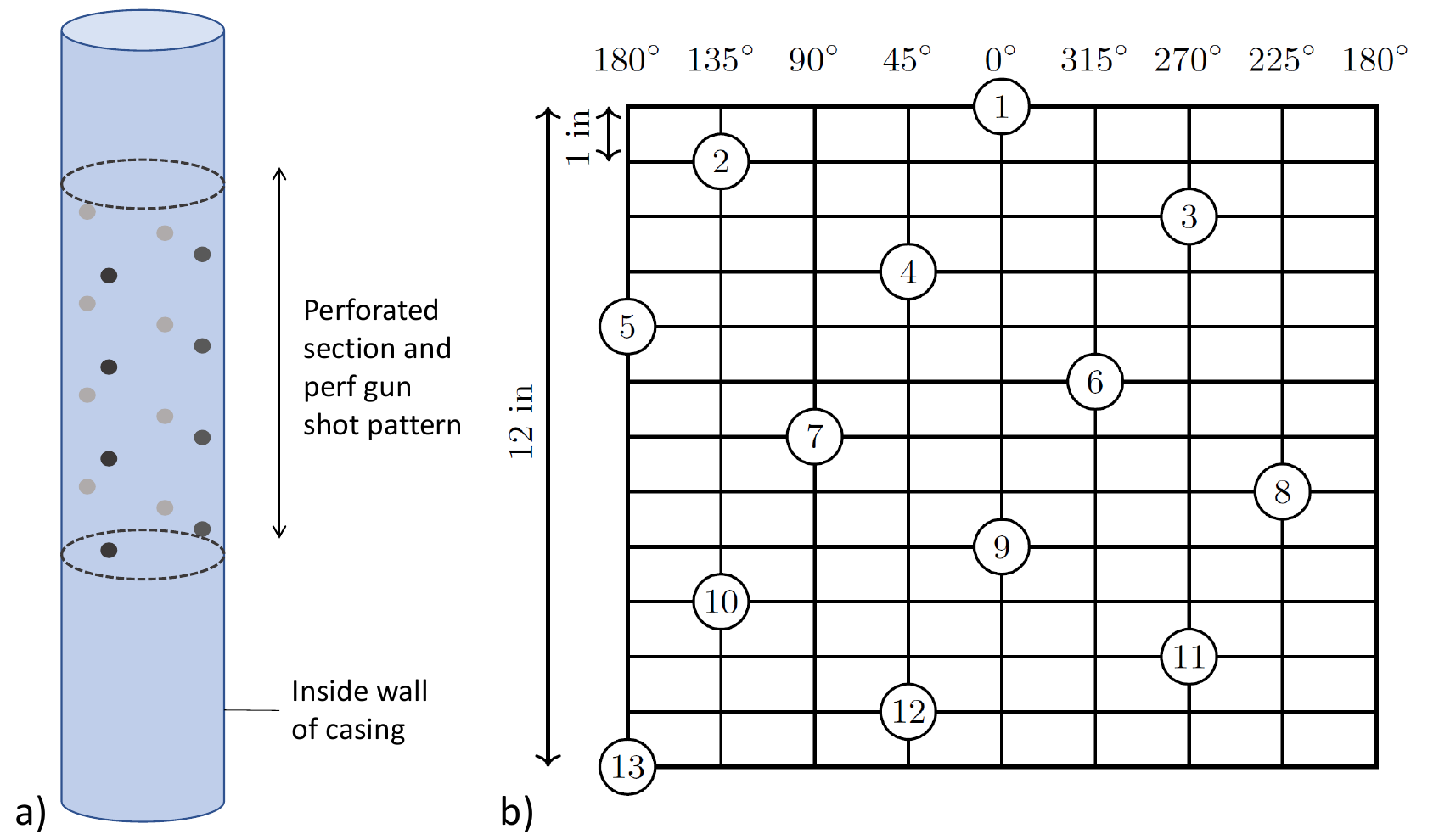}
	\caption{A multi-perforation pattern. a) Shot distribution around the inside of the well, from the perf-gun. b) Unwrapped two-dimensional helical perforation pattern example. Here the perforated section has an axial length of $12 in$ while the circumferential length is $\hat L = 2 \pi \hat R$, with $\hat R$ the casing radius; perforations are shown by the circles.}
	\label{fig:perforation_pattern}
\end{figure}

First, the depth of the gas source in the well must be determined and then a location above the source and near to caprock is selected for the squeeze operation. 
A perforation gun is lowered into the well and the well perforated along an interval, typically of length 1-3m; see \Cref{fig:perforation_pattern}a. This process creates a helical pattern of holes through the steel casing(s) and cement layer behind. These perforations typically penetrate into the formation rock around the well to a depth of $\sim 1$m or less with openings of a few centimeters in diameter, at the inner wall of the casing. The perforation pattern is usually described by the number of shots-per-foot (SPF) and by a phase angle between shots. If the inside surface of the well were to be \textit{unwrapped}, the pattern of holes is typically like that in \Cref{fig:perforation_pattern}b, but typically with $\sim 100$ perforations. Behind the casing in this 2D view, we must envisage that each hole is potentially connected via  narrow micro-annular channel. 

\begin{figure}
	\centering
\includegraphics[width=0.5\hsize]{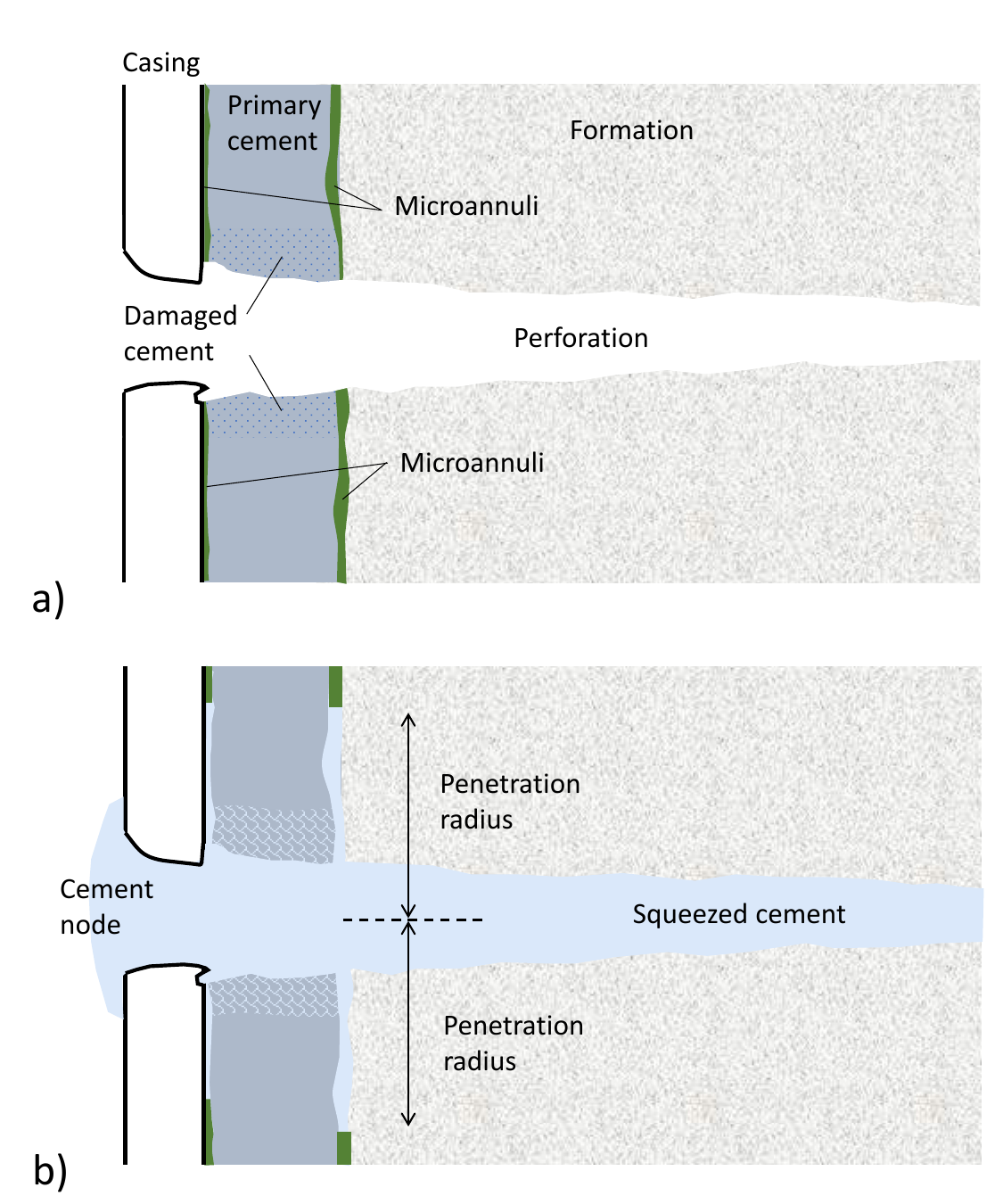}
	\caption{Schematic of the squeeze cementing operation. Schematics of the well and the perforated zone (a) and the cement slurry penetration into the perforation hole and the micro-annuli (b). }
\label{fig:schematic_squeeze}
\end{figure}

The cement slurry is pumped though tubing at the depth of the perforations, with pressure/rate applied at surface. Because the perforation aperture is significantly wider than the micro-annulus gap, the slurry initially flows into the perforations. Some slurry liquid may leak through the walls of the perforations into the formation, as the solid phase accumulates \cite{Binkley1958}. This growing filtration resistance increases the pressure as the perforations backfill towards the well. In the latter stages, as the pressure increases, the slurry is believed to be forced laterally into the  micro-annulus; see \Cref{fig:schematic_squeeze}. It only is this last part of the process that is considered in this paper.

A major challenge in predicting the outcome of squeeze cementing is due to the many uncertainties. First, the geometry of micro-annuli is highly uncertain and there is no direct measurements feasible in situ. General variations and characteristics are known approximately from both lab tests on scaled down systems and yard tests. The filling of $\sim 100$ perforations can only be inferred from surface pump pressures, meaning that the actual pressure experienced at the inlet of any particular perforation (i.e.~driving flow into the micro-annulus), may vary considerably. Although there is the possibility to adjust flow rate/pressure on the fly, more commonly the operation follows standard predetermined steps and procedures.

These above challenges and limitations highlight the need for a predictive tool that can be used to increase the probability of operational success. A predictive model that can predict the filling patterns of the cement slurry inside the micro-annuli while also providing the required pumping pressures is highly desirable. Such a model should be fast enough to enable simulation of hundreds of scenarios in order to address uncertainty through statistical evaluation of the results. 

\subsection{Modeling slurry penetration}
\label{sec:oldequations}

Although there are filtration models that are used to predict features of perforation filling \cite{Binkley1958}, these are mostly volumetric driven with little accounting for either cement rheology or particle migration effects. These are considered in \cite{Izadi2021}, although there is need for further work. Here we focus on the flow into the micro-annulus. The micro-annular gap behind the casing can be visualised, from \Cref{fig:perforation_pattern}b, as a form of perforated gap-varying Hele-Shaw cell. Indeed the aspect ratio is generally small ($1:100$), even considering that the perforations may only be spaced apart $\sim 10-15$cm.

Given the slurry viscosity and small gap, the fluid flow inside a micro-annulus is governed by the Stokes equations. The equations reduce further with the usual Hele-Shaw flow assumptions. Such flow problems with yield stress fluids have a long history of investigation, stemming initially from the two-dimensional gap averaged (2DGA) models  developed by \cite{Bittleston2002,Maleki2017,Pelipenko2004a,Pelipenko2004b} to model yield stress fluid flows in primary cementing applications. The basic model is developed from the following nonlinear flow law \cite{Bittleston2002}, which relates the areal flow rate $|\hat \nabla \hat \psi|$ to the pressure gradient $|\hat \nabla \hat p|$:
\begin{equation}
	\label{eq:arealflow_dim}
	|\hat{\nabla}\hat{\psi}| =
	\frac{\displaystyle{ n \left( |\hat{\nabla}\hat{p}| \hat{H} - \hat{\tau}_y \right)^{1+\frac{1}{n}}_+ \left( (n+1) |\hat{\nabla}\hat{p}| \hat{H} + n \hat{\tau}_y  \right) } }{(n+1)(2n+1)\hat{\kappa}^{1/n} |\hat{\nabla}\hat{p}|^2}.
\end{equation}
Here $\hat \tau_y$, $\hat \kappa$ and $n$ are the parameters of the Herschel-Bulkley model:  the yield stress, consistency and power-law index. The local thickness of the Hele-Shaw cell is  $2 \hat H$ is, where  $\hat H$ can spatially vary in the $\hat x-\hat y$ plane.   

The pressure gradient above can also be modified with buoyancy gradients, which play a key role in primary cementing, but these are unimportant here due to the very narrow gap. The stream function $\hat \psi$ is related to the gap-averaged velocity field $(\hat{\bar{u}},\hat{\bar{v}})$, by: $\hat{\nabla}\hat{\psi} = 2\hat{H} (-\hat{\bar{v}},\hat{\bar{u}})$. The streamlines and pressure contours are orthogonal, with the flow direction down the pressure gradient. On eliminating the pressure \cite{Bittleston2002,Maleki2017,Pelipenko2004a}, an elliptic partial differential equation can be derived that takes the form:
\begin{equation}
	\label{eq:elliptic_dim}
\hat{\mathbf{\nabla}} \cdot \left[  \left(\frac{\hat{\chi}( |\hat{\nabla}\hat{\psi}| ) + \hat{\tau}_y/\hat{H}}{|\hat{\nabla}\hat{\psi}|}  \right) \hat{\nabla}\hat{\psi}\right] = 0.
\end{equation}

The above model is used in \cite{Izadi2023} to model invasion of a yield stress fluid into diverse micro-annuli geometries. Having solved equation (\ref{eq:elliptic_dim}) at one timestep, the velocity field is reconstructed from $\hat \psi$, and the volume fraction $c(\hat x,\hat y,\hat t)$ is advanced in time by integrating forwards over one timestep: 
\begin{equation}
	\label{eq:conc_dim}
\frac{\partial}{\partial \hat{t}}[c\hat{H}] + \hat{\mathbf{\nabla}} \cdot \left[ c\hat{H} (\hat{\bar{u}},\hat{\bar{v}}) \right] = 0.
\end{equation}
In this procedure, it is necessary to provide closure laws for the fluid properties to use in (\ref{eq:elliptic_dim}), described as a function of $c$. There is some further process ambiguity here as it is unclear what fluid is initially in the micro-annulus that is being filled. Nevertheless, this procedure has proven effective in exploring typical variations in cement invasion, for realistic micro-annulus geometry variations \cite{Izadi2024}, and in using this to compare leakage rates before and after squeeze operations, using the leakage model from \cite{Trudel2023}.

Before moving on, we acknowledge some limitations in the approach outlined above. Firstly, as we consider narrow gaps of $\sim 100\mu$m range, questions regarding particle size become pertinent. Equation (\ref{eq:arealflow_dim}) assumes a single phase continuum description. While particle free and micro-cements may be used, many squeeze cement jobs are pumped with standard class G blends, which have median particle size $\lessapprox 20\mu$m. The slurry is mixed, leading to pre-induction reactions, and pumped in the dormant induction phase of the hydration reactions. The typical median size of partially reacted cement particles entering the micro-annulus is unknown, but $10-20\mu$m might be reasonable. We expect blockage effects to become important in apertures of $\approx 3$ particle diameters \cite{Thaika2025,Wang2018}, which certainly represents tighter micro-annuli. In \cite{Izadi2026} the earlier model of \cite{Izadi2023} was modified to represent particle-size blockage by allowing $\hat{\tau}_y \to \infty$ as $\hat{H}$ falls below a critical size. A second consideration in models such as (\ref{eq:arealflow_dim}), is overcoming capillary effects in the initial placement, e.g.~if displacing a gas from the micro-annulus. These effects are not considered further below.

\section{Fast predictive model}
\label{sec:equations}

The key advance underlying this paper is not to compute the transient evolution of the slurry, via (\ref{eq:conc_dim}) or any other model. Instead, we focus on predicting the final extent of the invading cement slurry. We observe that in (\ref{eq:arealflow_dim}), the first term in the right-hand side, i.e.~$\left( |\hat{\nabla}\hat{p}| \hat{H} - \hat{\tau}_y \right)^{1+\frac{1}{n}}_+$, states that the pressure gradient, $|\hat \nabla \hat p|$, should be larger than $\hat \tau_y/\hat H$ to have flow. Locally, we may define:
\begin{equation}
	\label{eq:dPc}
	\hat \delta \hat P_c = \frac{\hat \tau_y \, \hat \delta \hat s}{\hat H(\hat x,\hat y)}.
\end{equation}
where $\hat \delta \hat s$ is differential length element along a chosen path. The pressure difference $\hat \delta \hat P_c$ is a critical pressure required to initiate the flow along the chosen path.

During squeeze cementing, assuming a fixed injection pressure, the cement slurry is injected into the perforated zone and after filling the perforation finds its path into the micro-annulus. The cement slurry penetrates to a certain distance from the perforation before stoppage, which is due to a balance between the pressure gradient and the slurry's yield stress. Since the invasion of cement slurry is relatively fast, we ignore the transient dynamics. In addition, we ignore the effects of the secondary fluid initially present in the perforation and micro-annulus (gas or a watery prewash fluid), i.e.~effectively capillary pressures and viscous resistance are assumed insignificant relative to yield stress effects. In this situation, we may conclude that the cement slurry penetrates in any direction within the micro-annulus a distance from the perforation, at which the applied pressure $\hat \Delta \hat P$ balances yield stress effects preventing further penetration. 
Alternatively we can ask: what pressure is needed for cement slurry to reach a given point A, that is distant from the perforation position P? 

Ignoring the dynamics of the actual flow, we argue that at each incremental penetration, $\hat \delta \hat s$, the minimum pressure drop required is in fact the limiting pressure $\hat \delta \hat P_c$ defined in \Cref{eq:dPc}. Therefore, the total pressure drop required to pump the cement slurry from the perforation point P to point A is the integral of the incremental critical pressures along the path that minimizes such an integral. This means that the problem reduces to solving a geodesic based on the micro-annulus gap size distribution and the slurry's yield stress:
\begin{equation}
	\label{eq:DPc}
	\hat \Delta \hat P_c = \hat \tau_y \, \textnormal{min} \left\{\int_{\textnormal{P}}^{\textnormal{A}} \frac{\textnormal{d}\hat s}{\hat H(\hat x,\hat y)}  \right\},
\end{equation}
where the minimum is taken over possible paths connecting $A$ to $P$.
Since at each incremental walk through the minimal path, we integrate the local limiting pressures $\hat \delta \hat P$, it seems $\hat \Delta \hat P_c$ should be an upper bound for the real pressure difference required that can be obtained from CFD. We will further evaluate this.    

\subsection{Directed walk (DW) algorithm}

To proceed, we first make the equations dimensionless. We assume a square domain for simplicity. All distances within the $\hat x-\hat y$ plane are scaled with $\hat L = 2 \pi \hat R$, which is the circumferential length of the unwrapped micro-annulus ($\hat R$ is the casing radius). The micro-annulus half-gap thickness, $\hat H$, is scaled by its mean value ($\hat H_0$). Therefore, we might scale the pressure with a value $\hat P_0$, which is taken to be representative of the pressure drop required for the slurry to penetrate along the length $\hat L$ in a uniform micro-annulus with the average gap size $\hat H_0$. This pressure becomes $\hat P_0 = {\hat \tau_y \hat L}/{\hat H_0}$. Therefore, the dimensionless form of \Cref{eq:DPc} becomes: 
\begin{equation}
	\label{eq:DPc_dimensionless}
	\Delta P_c = \textnormal{min} \left\{ \int_{\textnormal{P}}^{\textnormal{A}} \frac{\textnormal{d} s}{ H( x, y)} \right\},
\end{equation}
Based on the above scaling, imposing an injection pressure drop $\Delta P_c=1$ (i.e.~$\hat P_0$), the slurry can fully seal an ideal uniform micro-annulus with a gap size of $H=1$ (i.e.~$\hat H_0$): the cement penetrates a unit radial distance before stopping. The above scaling also leads to a fixed \textit{yield number}, i.e.~$Y=\hat \tau_y \hat L/ (\hat P_0 \hat H_0)=1$. The yield number, $Y$, represents the yield stress resistive force divided by a stress that is representative of the the driving force.

\begin{figure*}
	\centering
	\includegraphics[width=0.35\hsize]{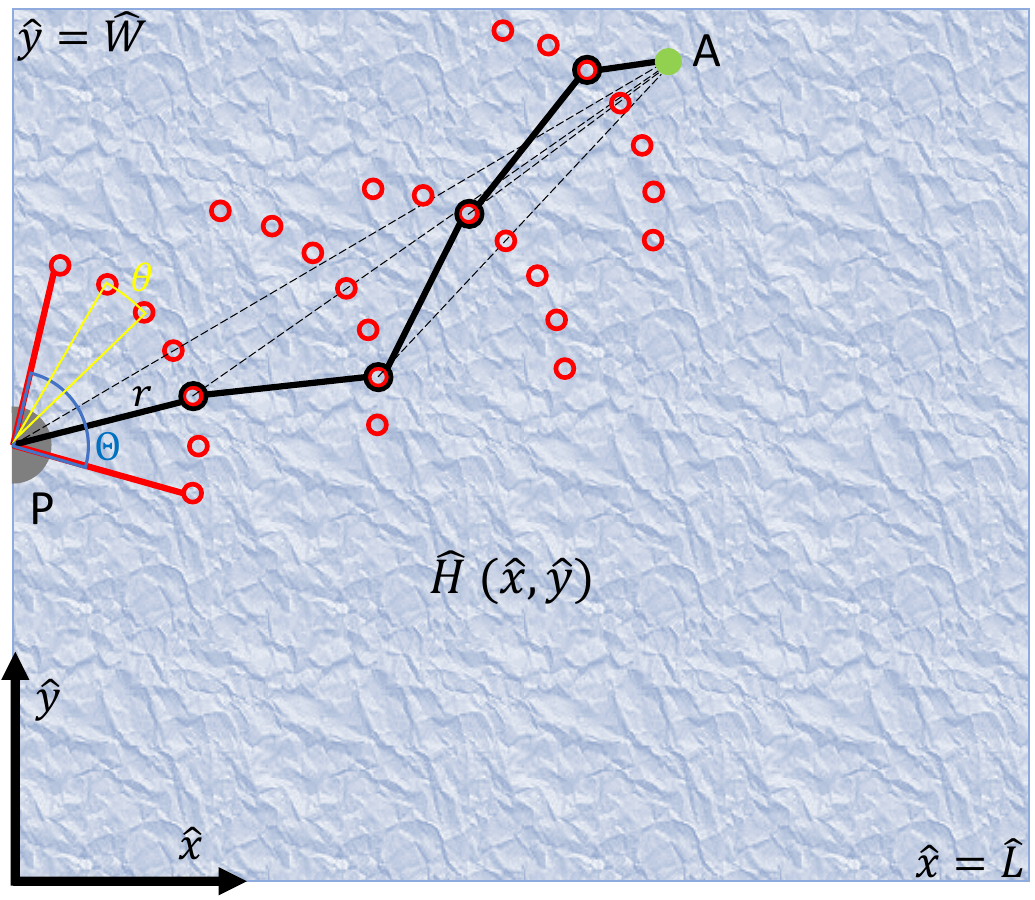}\hspace{0.4cm}
	\includegraphics[width=0.42\hsize]{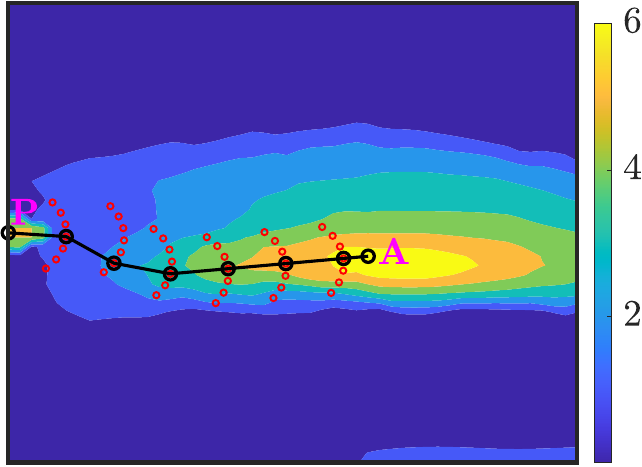}
	\caption{Schematic of the Directed Walk algorithm (left) and a sample case (right). Here, the walk is from P to A and the colourmap represents the scaled micro-annular thickness.}
	\label{fig:schematic}
\end{figure*}

To solve the above geodesic problem computationally, we introduce a novel algorithm called a \textit{Directed Walk} (DW). A schematic of this method is illustrated in \Cref{fig:schematic} (left panel). The main idea is to locally minimize each individual step in a walk that starts in the perforation zone P and progresses toward the target point A. To this end, when advancing from a point $B_i$ (which may be any point in the domain, starting with $B_1 =$ P), we assume a \textit{view angle} $\Theta$ whose bisector is oriented toward A. This view angle restricts the set of directions explored at each walk, while ensuring that the target point A remains reachable. The step size is set to $r$ and should be larger than (or equal to) the grid cell size that is used to represent  $H$. At each walk, the view angle is subdivided into smaller sectors ($\theta$), which discretise the admissible walking directions. We then locally minimize the path by selecting the minimum step direction among all possible discrete directions ($\theta_i$) possible at $B_i$:
\begin{equation}
	\label{eq:DPi}
	\Delta P_{c,r} = \, \min_{\theta_i} \left\{\int_{\textnormal{B}_i}^{\textnormal{B}_i+r} \frac{\textnormal{d}s_{\theta_i}}{H(x,y)} \right\}.
\end{equation}
To calculate the above integral for each individual walk, we use a Gauss–Legendre quadrature with two points, i.e.~the starting point $B_i$ and each potential end point. 

A sample of optimum path from perforation P towards point A for a typical micro-annulus geometry is calculated by the DW algorithm and shown in \Cref{fig:schematic} (right panel). In this example, a relatively large step size, $r$, is used to better illustrate how the path with minimum pressure difference is found. This figure indicates that the optimum path follows the locally thickest parts of the domain, where $1/H$ is smallest. In this example, $\Theta=90^\circ$ and $\theta=15^\circ$. Therefore, for each step we have $N$ admissible paths, where $N=\Theta/\theta + 1$, whose end-points are represented by the red circles. In this example, $N=7$. At each step, the optimum path connects to the red circle that minimizes the integral in \Cref{eq:DPi}.     

Evidently, the success of the DW algorithm depends on the function $H(x,y)$. For this we generate micro-annular gaps using the same model as \cite{Trudel2023}, which generally gives $O(1)$ variations in $H(x,y)$ in the azimuthal direction and slower variations along the well axis. In the contour plots presented in this paper, the vertical axis $y$ represents the azimuthal direction, while the horizontal axis $x$ represents the axial direction of the wellbore. In \ref{sec:sensitivity}, the sensitivity of the model to parameters $\Theta$, $\theta$ and $r$ is studied at length. The set of values $\Theta=90^\circ$, $\theta=15^\circ$ and $r=h$, where $h$ is the grid size used to represent $H(x,y)$, were found to provide us with the optimal configuration. We use this parameter set for all model computations below.

\section{Results}
\label{sec:results}

\subsection{Benchmarking the DW algorithm}
\label{sec:DW_tests}

The Directed Walk (DW) algorithm provides a path that approximates the minimizer of  \Cref{eq:DPc_dimensionless}. In fact, the DW algorithm attempts to solve the classical \textit{shortest path} problem. As such it can be compared with other shortest path algorithms, among which the \textit{Dijkstra} algorithm is one of the best-known methods. Considering any arbitrary path cost functional 
\[  \int_{\textnormal{P}}^{\textnormal{A}} \frac{\textnormal{d} s}{ H( x, y)}, \]
the Dijkstra algorithm finds the path between the two points P and A, that minimizes the functional. In doing this it finds a global minimum for the path, based on the underlying network assumed. On the other hand, the DW algorithm allows us to evaluate the effects of locality. Numerically, both the DW and Dijkstra algorithms receive a 2D matrix of $H$ values of the same size as input. In the Dijkstra algorithm, a graph consisting of nodes and weighted edges is first generated from the matrix $H$, and then the shortest paths are calculated. The edge costs are determined based on $1/H(x_i,y_j)$, assuming $H>0$, and should account for the distance between connected nodes. A connectivity of 4 or 8 can be considered between each node and its neighboring nodes. A connectivity of 4 permits only horizontal and vertical edges, whereas a connectivity of 8 additionally permits diagonal edges. Here, we considered a connectivity of 4. On the other hand, in the DW algorithm, the matrix values $H$ are used to interpolate a function $H(x,y)$, and the shortest paths are calculated by finding the locally shortest steps that minimize the cost functional. In the current version of the DW algorithm, for every new target point $A$, we start from the perforation point $P$ and calculate the shortest path. A more computationally efficient approach is to take advantage of the paths already found for other target points enroute to $A$. This approach is under development.

\begin{figure}
	\centering
	\includegraphics[width=0.49\hsize]{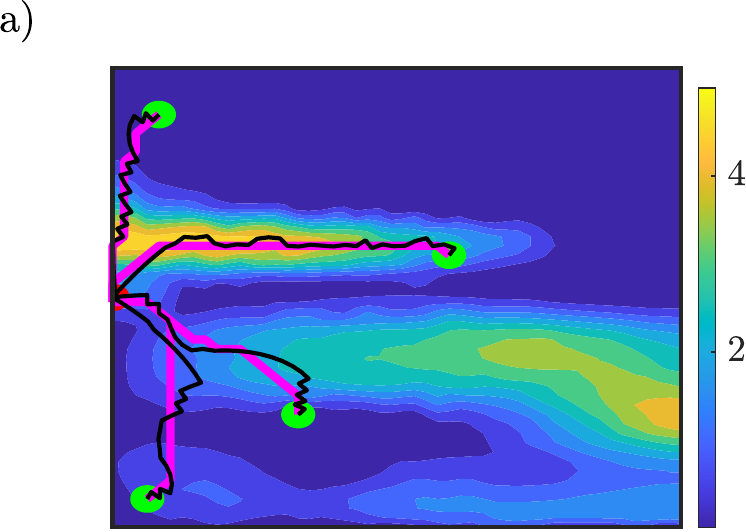}
	\includegraphics[width=0.49\hsize]{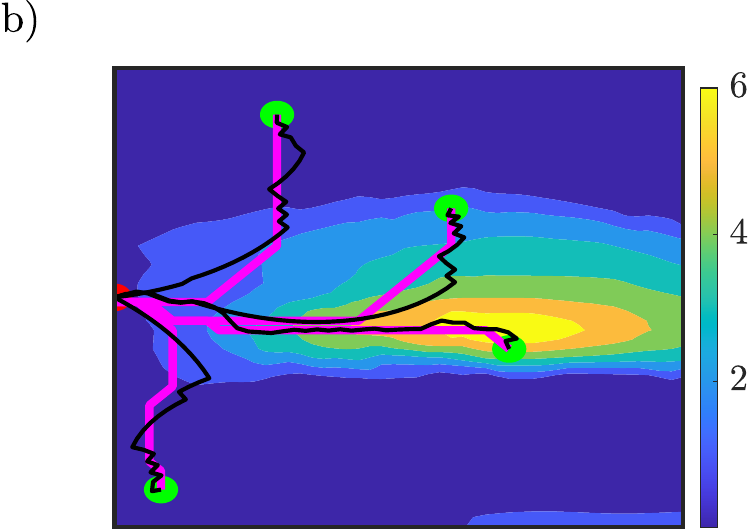}\\
	\includegraphics[width=0.49\hsize]{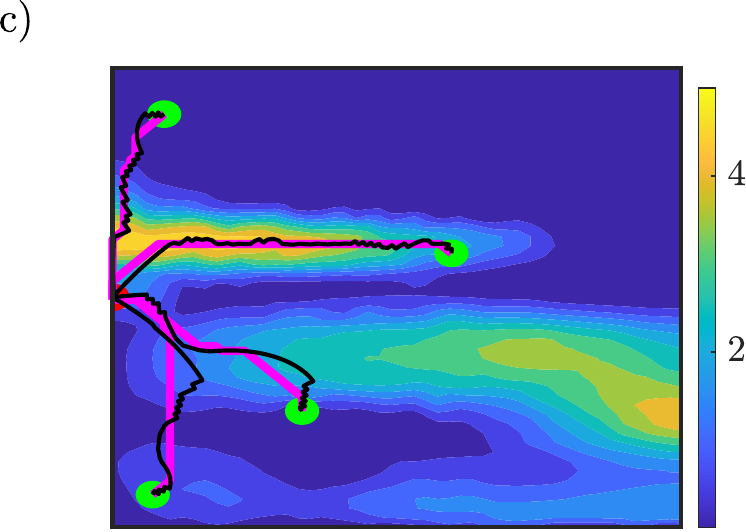}
	\includegraphics[width=0.49\hsize]{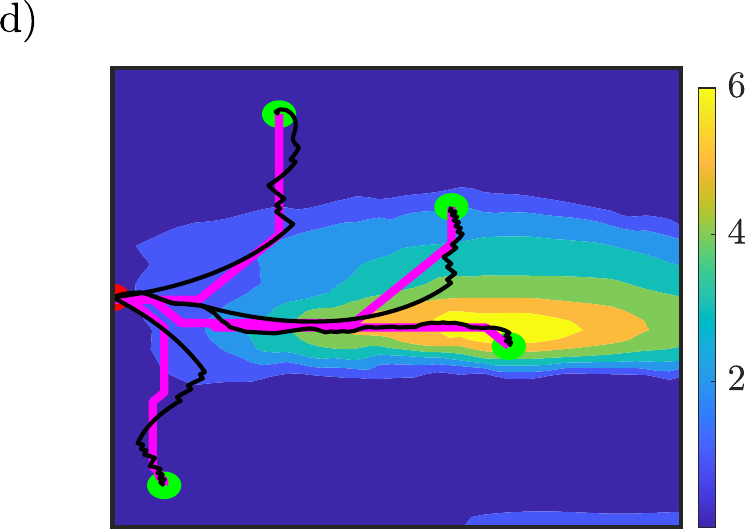}
	\caption{Shortest path (from the red circle to each of green ones) calculated by the Dijkstra's and Directed Walk algorithms for two different $H$. a,b) mesh: 50 $\times$ 50; c,d) mesh: 100 $\times$ 100. }
	\label{fig:valid_Djistra}
\end{figure}

\Cref{fig:valid_Djistra} shows the shortest paths between the perforation (shown with a red semi-circle) and four different points (shown by the green circles), as calculated based on our DW algorithm (the black line) and by the Dijkstra algorithm (the magenta line). The paths calculated by the DW algorithm tend to oscillate around the shortest path. We can see zig-zag patterns in the paths found by the DW algorithm, which are caused by the fact that this algorithm only searches for local minima, whose direction can suddenly change from one step to the next. Using a finer mesh for the domain cost $1/H(x,y)$, i.e.~smaller $h$, can further smooth the zig-zag patterns. This is also true for the Dijkstra algorithm, where a finer $H$ results in a denser graph and hence a smoother path. The zigzag approximation by the DW algorithm contributes to a larger prediction of $\Delta P_c$.

The advantage of the DW algorithm is its conceptual simplicity and fast computation. The latter is important, given that we are not only interested in a single shortest path, but in fact would like to calculate the minimal pressure cost of every point in the flow domain. \Cref{tab:computation time} shows that for a mesh of $50 \times 50$, the average computational time of the DW algorithm for calculating the shortest path from the perforation to all points within the domain (shown in \Cref{fig:valid_Djistra}) is about 2 seconds on a single core. For $100 \times 100$ and $150 \times 150$ meshes, the DW algorithm takes about 8 and 25 seconds, respectively. In the DW algorithm, we can adjust the parameters $r$, $\theta$, and $\Theta$ to obtain even faster calculations (see \Cref{tab:computation time}). Overall, these observations show that the DW algorithm developed in this work is remarkably fast and finds paths that are close to the unique shortest path of the Dijkstra algorithm. 

\begin{table}[htbp]
	\centering
	\caption{Average computation time (in seconds) required to calculate the shortest paths from the perforation (point P; red circle in \Cref{fig:valid_Djistra}) to all points in the domain using the Directed Walk algorithms.}
	\label{tab:computation time}
	\begin{tabular}{l l l}
		\hline
		Mesh size &\quad \quad  DW ($r=h$) &\quad \quad DW ($r=2h$) \\
		\hline
		$50 \times 50$ &\quad \quad $\sim$2 s &\quad \quad $\sim$2 s \\
		$100 \times 100$ &\quad \quad $\sim$8 s &\quad \quad $\sim$5 s \\
		$150 \times 150$ &\quad \quad $\sim$25 s &\quad \quad $\sim$14 s \\
		\hline
	\end{tabular}
\end{table}

We now compute $\Delta P_c$, from \Cref{eq:DPc_dimensionless}, for all points within the domain, i.e.~$A: (x_i,y_j)_{i=1:n_x,, j=1:n_y}$, where $n_x$ and $n_y$ are the number of grid points in the $x$ and $y$ directions, respectively. This gives a contour map of the critical pressure differences $\Delta P_c$ required to reach all points. Viewed differently, a contour of constant $\Delta P_c$ gives the boundary of the area that can be filled by the cement slurry at a given pressure difference $\Delta P = \Delta P_c$. We have taken the pressure $\hat P_0=\hat \tau_y \hat L / \hat H_0$, at the entry to the micro-annulus, as the reference pressure. Therefore, the contour $\Delta P_c=1$ marks the region around the perforation that the cement slurry can fill, with pressure $P=1$ at the perforation, falling to $P=0$ at the boundary, where the cement slurry stops.  

\begin{figure*}
	\centering
	\includegraphics[width=0.25\hsize]{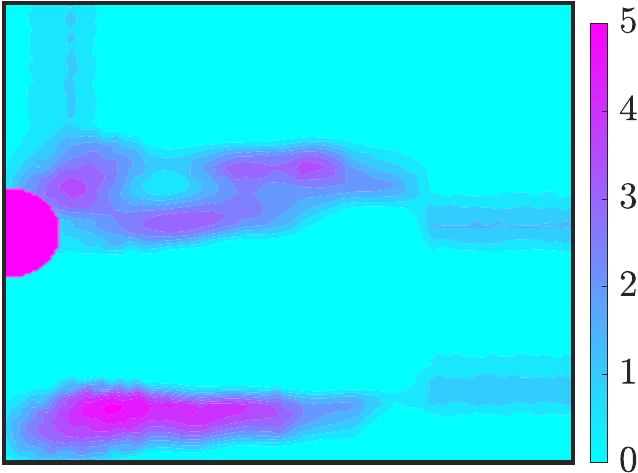}
	\includegraphics[width=0.23\hsize]{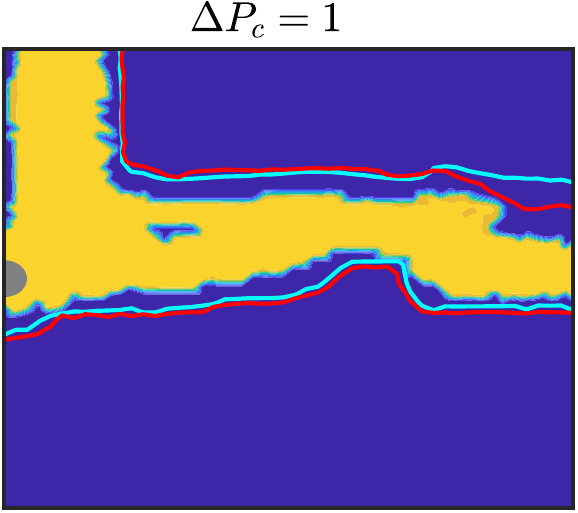}
	\includegraphics[width=0.23\hsize]{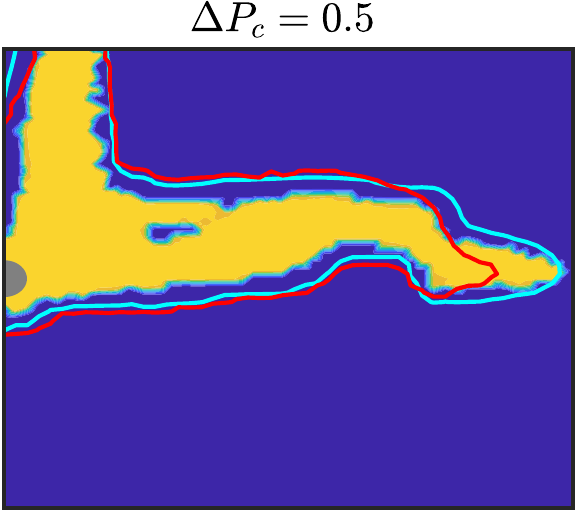}
	\includegraphics[width=0.23\hsize]{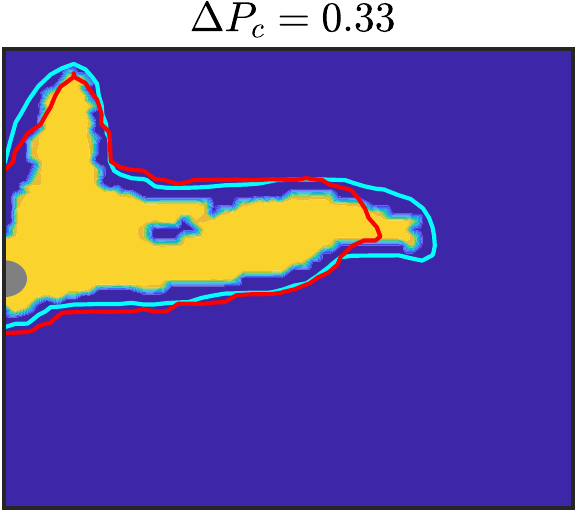}
	\includegraphics[width=0.25\hsize]{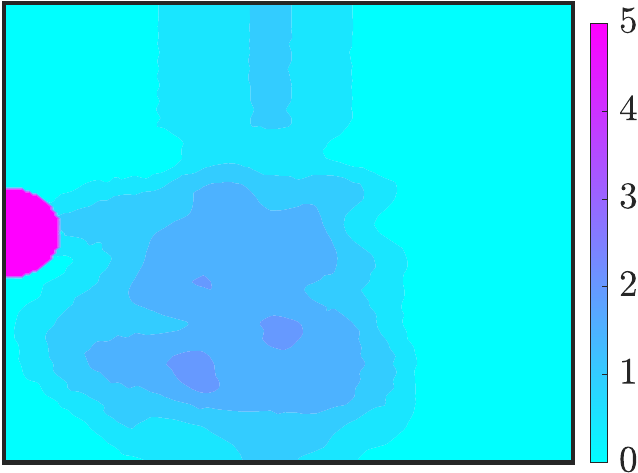}
    \includegraphics[width=0.23\hsize]{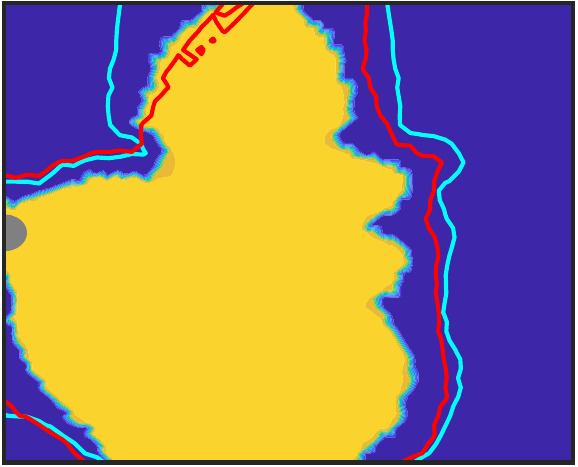}
    \includegraphics[width=0.23\hsize]{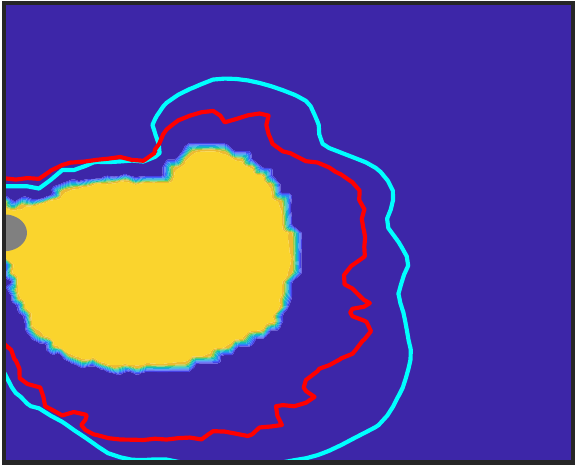}
    \includegraphics[width=0.23\hsize]{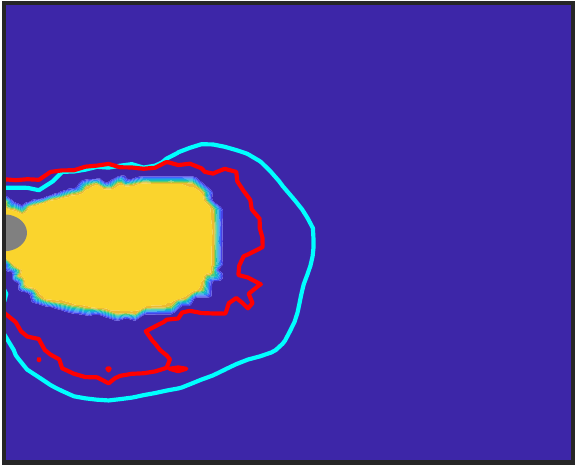}
	\includegraphics[width=0.25\hsize]{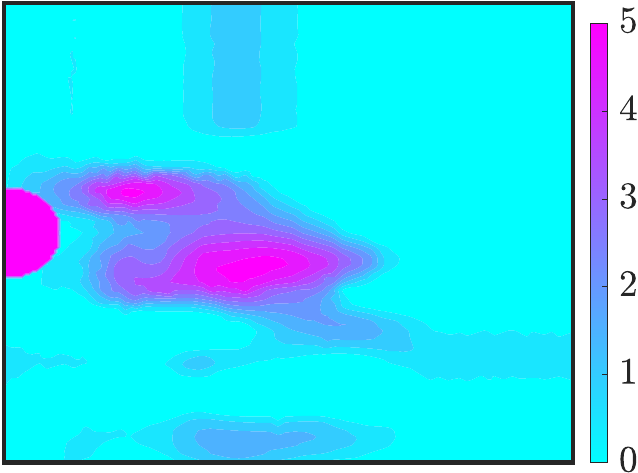}
    \includegraphics[width=0.23\hsize]{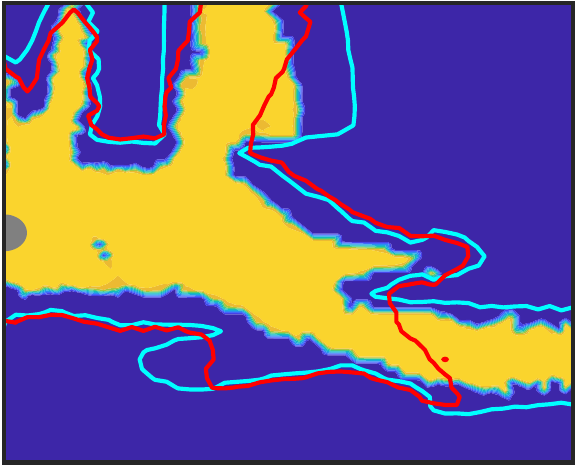}
    \includegraphics[width=0.23\hsize]{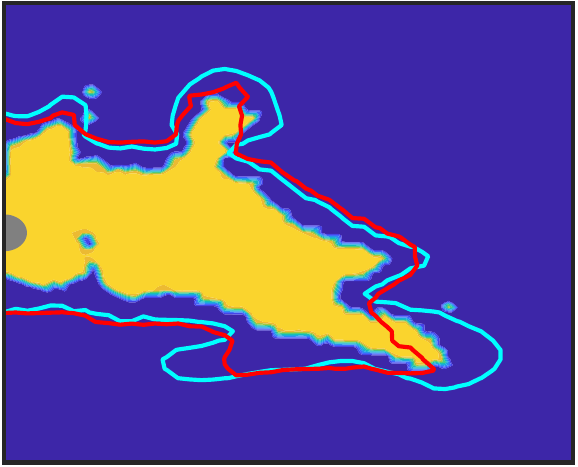}
    \includegraphics[width=0.23\hsize]{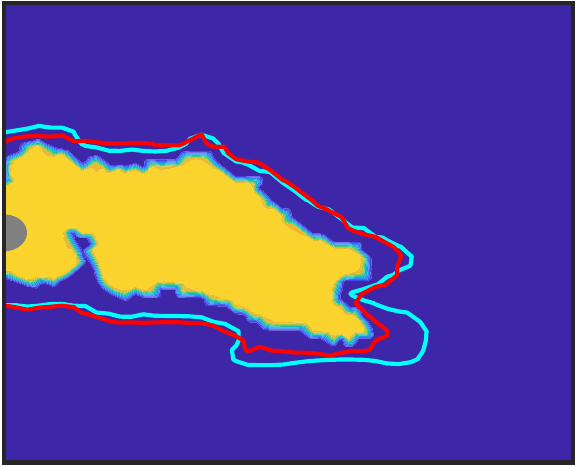}    
	\includegraphics[width=0.25\hsize]{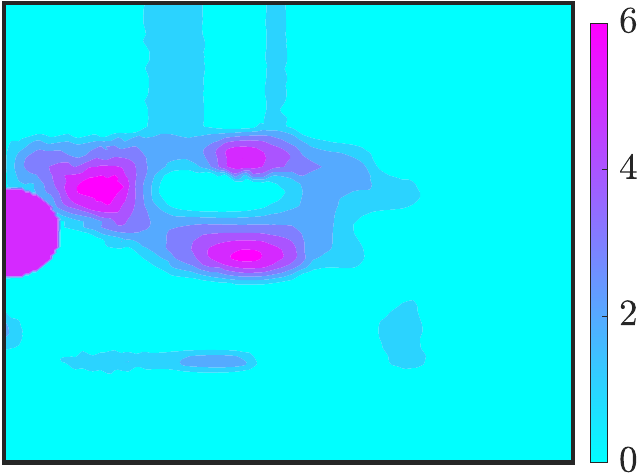}
\includegraphics[width=0.23\hsize]{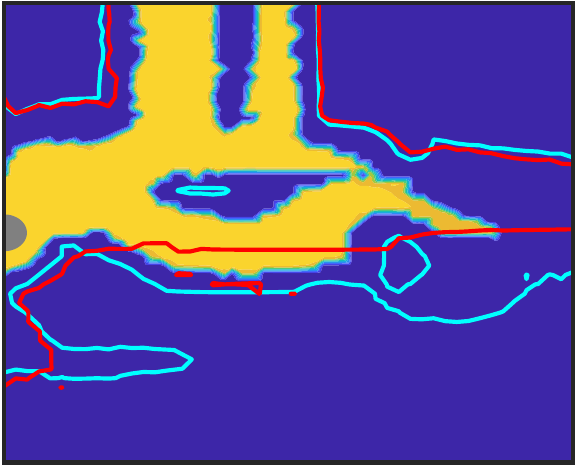}
\includegraphics[width=0.23\hsize]{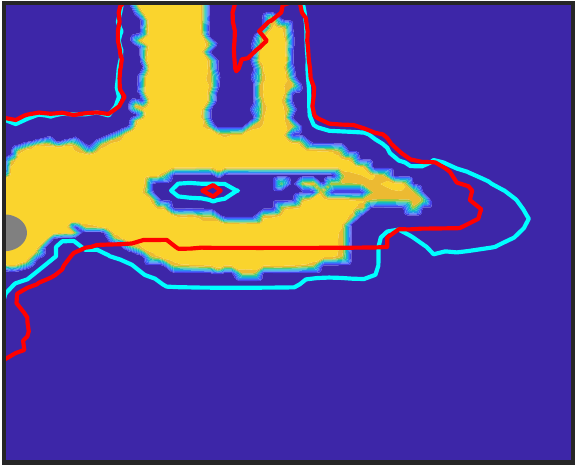}
\includegraphics[width=0.23\hsize]{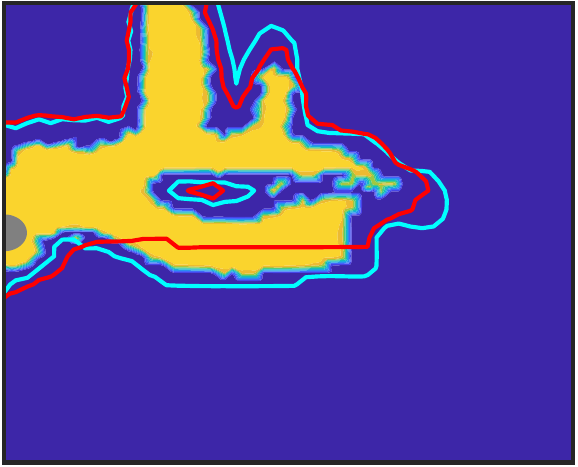}
	\includegraphics[width=0.25\hsize]{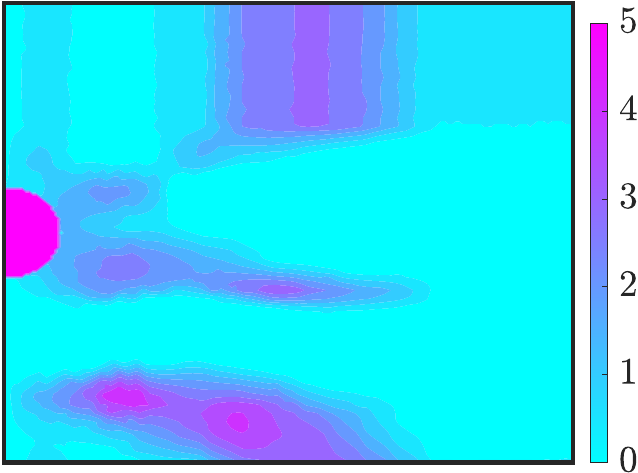}
\includegraphics[width=0.23\hsize]{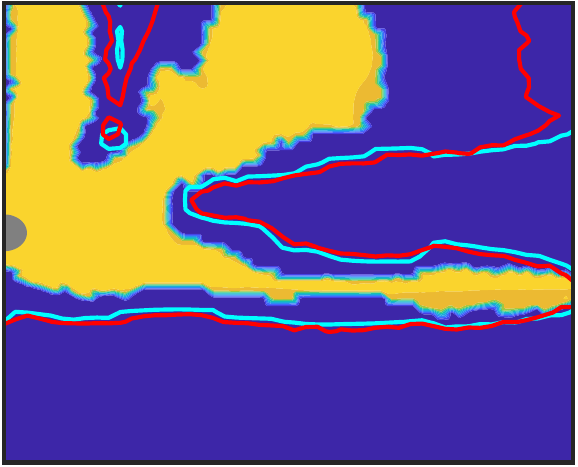}
\includegraphics[width=0.23\hsize]{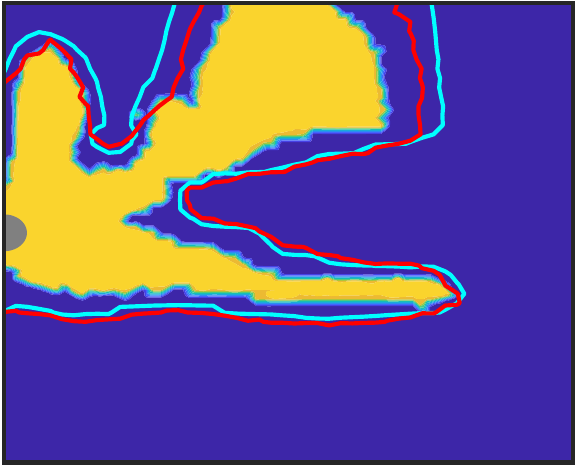}
\includegraphics[width=0.23\hsize]{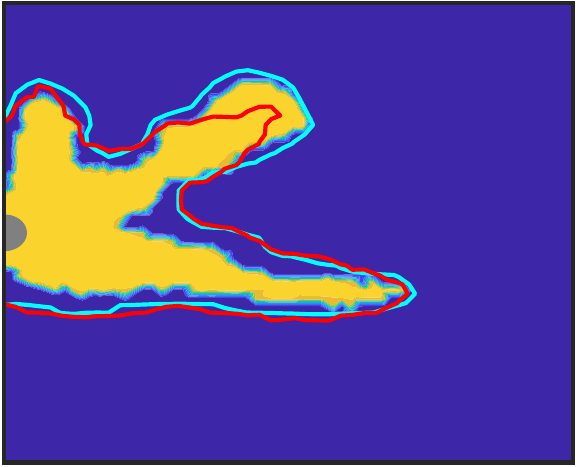}
	\includegraphics[width=0.25\hsize]{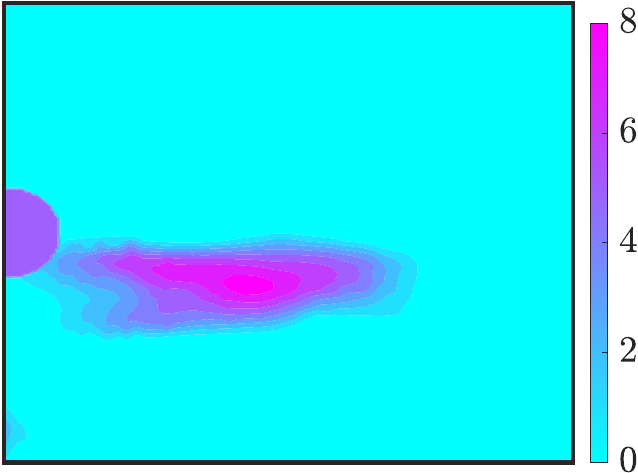}
\includegraphics[width=0.23\hsize]{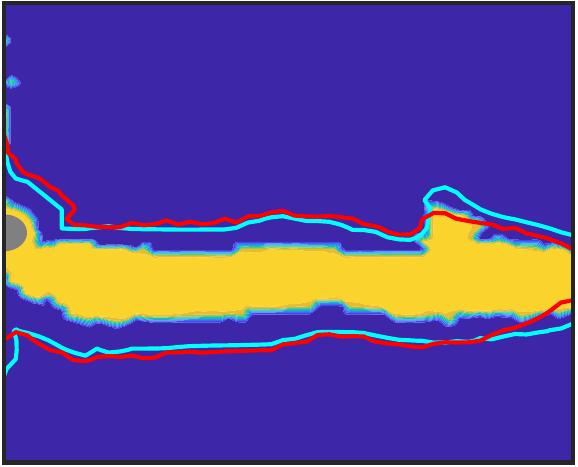}
\includegraphics[width=0.23\hsize]{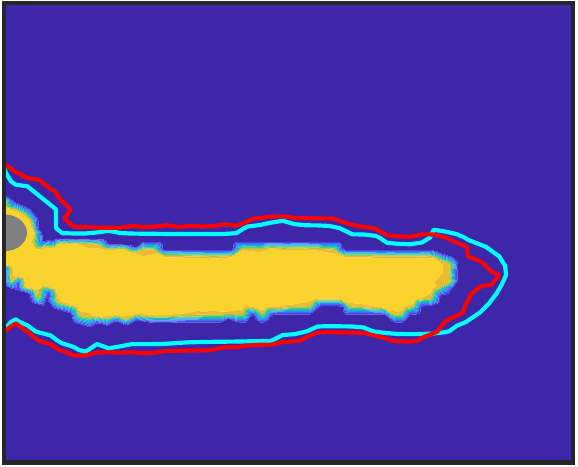}
\includegraphics[width=0.23\hsize]{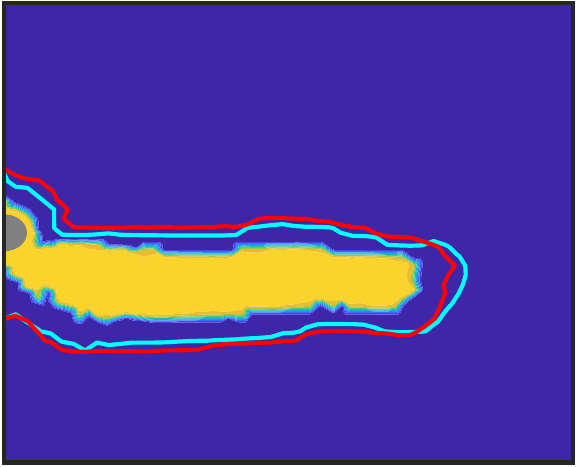}      
	\caption{Comparison between the cement penetration at the stoppage time obtained from the CFD simulation (color), the directed walk (red line) and the Dijkstra's algorithm (cyan line). The left column show the geometries of micro-annuli. Here, six different geometries at three $\Delta P_c$ values were studied. Perforation is show by the gray semi-circle.}
	\label{fig:valid}
\end{figure*}

As further illustration, we calculate the filled volume of cement slurry using the DW and Dijkstra algorithms for six different micro-annulus geometries, where the perforation is located at the middle of the left boundary. We then compare these results with the predictions of the transient CFD model developed in \cite{Izadi2023}. In \Cref{fig:valid}, the left column shows the micro-annulus thickness profile $H(x,y)$, while the other 3 columns show the predictions of the CFD, DW, and Dijkstra models at fixed $\Delta P_c$ values. For example, in the second column from the left, results are presented for $\Delta P_c=1$. The final contour of $c(x,y,t)$ computed from the CFD model is shown in the colourmap, where yellow represents the cement slurry ($c(x,y,t)=1$). The boundary between the yellow and blue regions marks the cement stoppage location predicted by the CFD model. The corresponding boundaries predicted by the DW and Dijkstra's models are shown by red and cyan contours, respectively.

For a fixed pressure difference $\Delta P_c=1$, the CFD results generally indicate that the cement slurry primarily penetrates through the thicker regions of the micro-annulus. On decreasing the pressure, the cement penetrates less and the filled volume decreases. These qualitative patterns are also well captured by both the DW and Dijkstra methods. In addition, both models predict some details of the filled-region shape. However, both DW and Dijkstra predict a larger filled volume than the CFD results, with the Dijkstra method predicting an even larger volume than the DW method. Evidently, as each method involves different discrete representation, differences are expected. However, also there are physical differences in what is computed.

The CFD model is dynamic and nonlinear. At each timestep the pressure gradients calculated depend on $c(x,y,t)$ and the speed of the penetration front advances also does. There is no guarantee that the front moves uniformly towards its final state through a sequence of contours of $\Delta P_c$, although the final static position should represent a pressure contour. Secondly, the transient flow moves fast initially and then slows asymptotically. An increasing proportion of the total pressure drop is taken up by the critical pressure, with the remainder overcoming the  viscous resistance. The latter is captured in the nonlinear function $\hat{\chi}$ of (\ref{eq:elliptic_dim}), which can remain significant close  stoppage since $\hat{\chi} \sim |\hat{\nabla} \hat{\psi}|^{n/(n+1)}$ as $|\hat{\nabla} \hat{\psi}| \to 0$; see \cite{Pelipenko2004a}. The computation is stopped at a given tolerance between values of $c(x,y,t)$ at successive timesteps; see \cite{Izadi2023} for examples. The above features mean that we expect the least penetration at a given $\Delta P_c$ from the CFD model results. 

Regarding the comparison of DW and Dijkstra methods, as commented earlier, in general the critical pressure difference computed by the DW model is larger than that computed by the Dijkstra method. This implies that, at a fixed $\Delta P_c$, the cement slurry can penetrate further as predicted by the Dijkstra method than in the DW method. Where we see the largest discrepancies between methods, tends to be in regions where $H(x,y) $ is small and the CFD predicts no penetration.

\begin{figure}
	\centering
	\includegraphics[width=0.45\hsize]{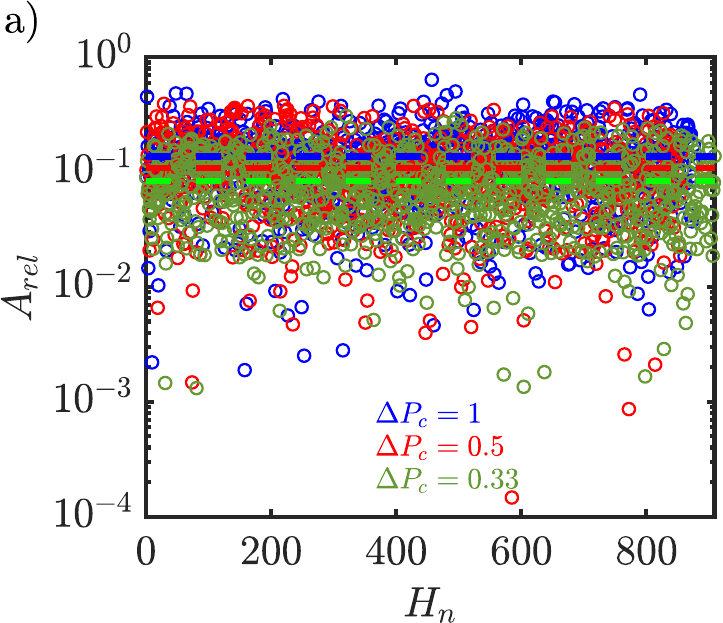}\hspace{0.2cm} \includegraphics[width=0.45\hsize]{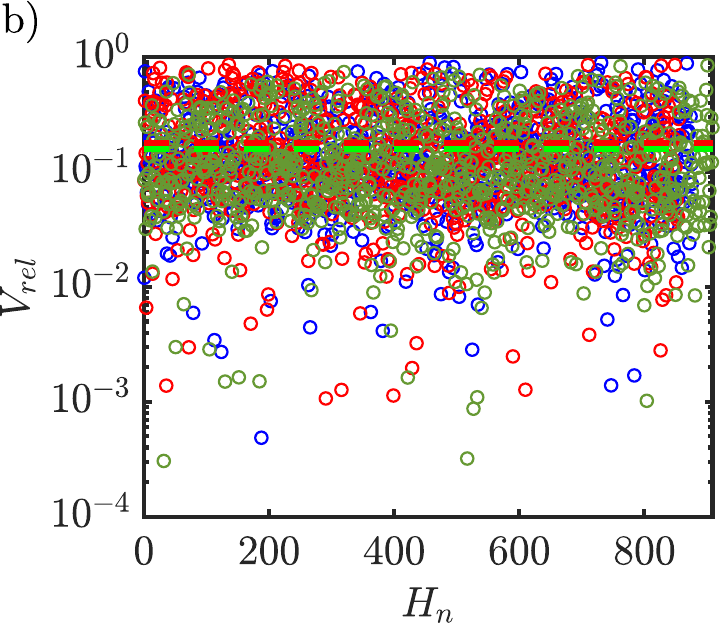} 
	\caption{Relative error between the filled area (a) and volume (b) predicted by the DW and numerical simulation methods for about 900 geometries and three $\Delta P_c$.}
	\label{fig:Error_area}
\end{figure}

{\color{black}We can easily calculate the slurry \textit{penetration area}. For example, for the CFD simulations shown in \Cref{fig:valid}, we only need to calculate the area of the yellow region. Having predicted the penetration area, we can integrate $H(x,y)$ over this area to compute a \textit{filled volume}. We can then define the relative errors in the predicted penetration area and volume between the CFD and DW predictions as $A_{rel} = (A_{DW}-A_{CFD})/A_{t}$ and $V_{rel} = (V_{DW}-V_{CFD})/V_{t}$, respectively, where $A_t=V_t=1$ are the total area and volume of the micro-annulus, respectively, and are equal to one because of the scaling.} In \Cref{fig:Error_area}, the relative errors between the filled areas and volumes predicted by the DW and CFD models are compared. This comparison is conducted for about 900 micro-annulus geometries and three values of $\Delta P_c$. In both panels, the average error is found to be around $10\%$, which is acceptable given the inherent uncertainty in squeeze cementing operations.
Overall, based on the comparisons presented in Figures \ref{fig:valid_Djistra}--\ref{fig:Error_area}, we believe that the DW model provides predictions that are comparable with the CFD results, but sufficiently fast to be used for process design and evaluation.               

\subsection{Single perforation}
\label{sec:single_perf}

\begin{figure*}
	\centering
	\includegraphics[width=0.3\hsize]{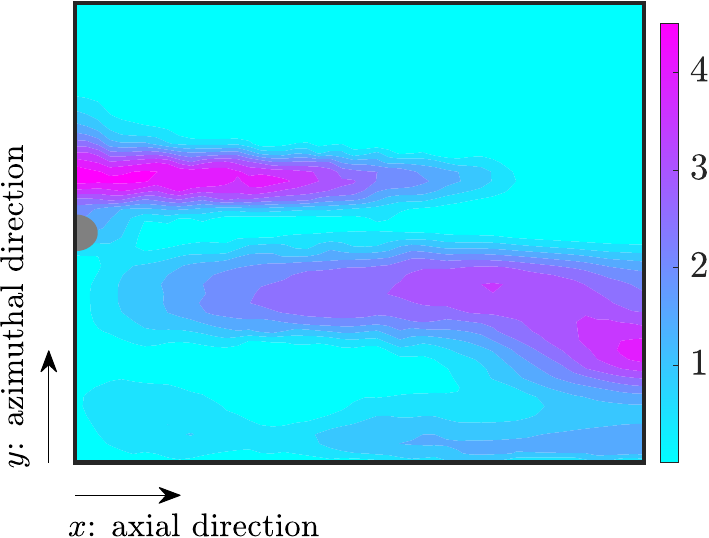}\hspace{0.4cm}
	\includegraphics[width=0.3\hsize]{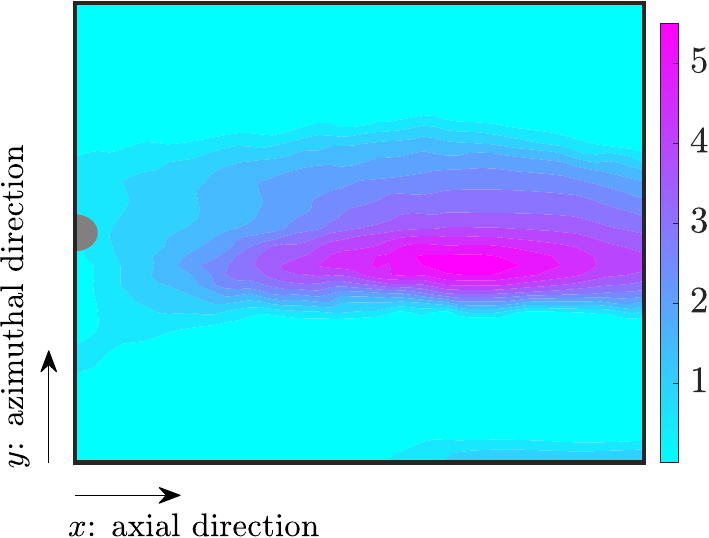}\hspace{0.4cm}
    \includegraphics[width=0.3\hsize]{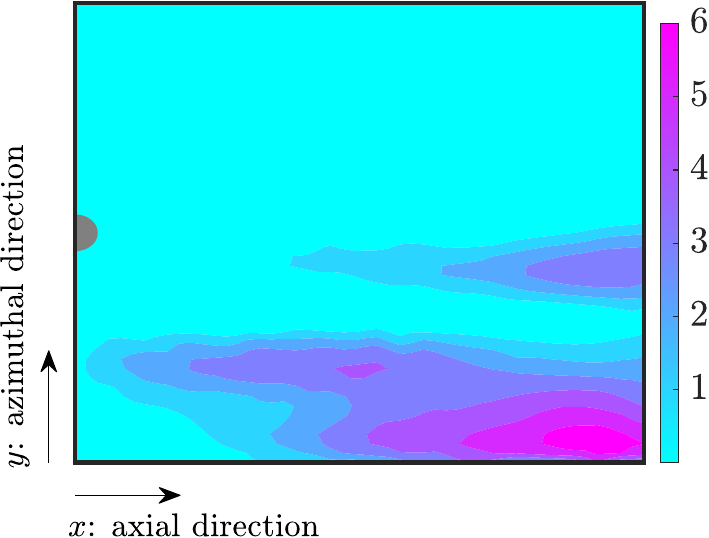} \\ \vspace{0.2cm}
    \includegraphics[width=0.325\hsize]{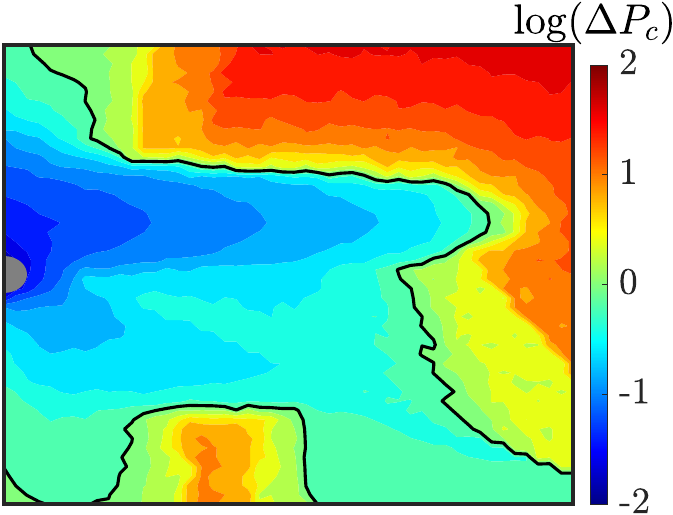} 
	\includegraphics[width=0.325\hsize]{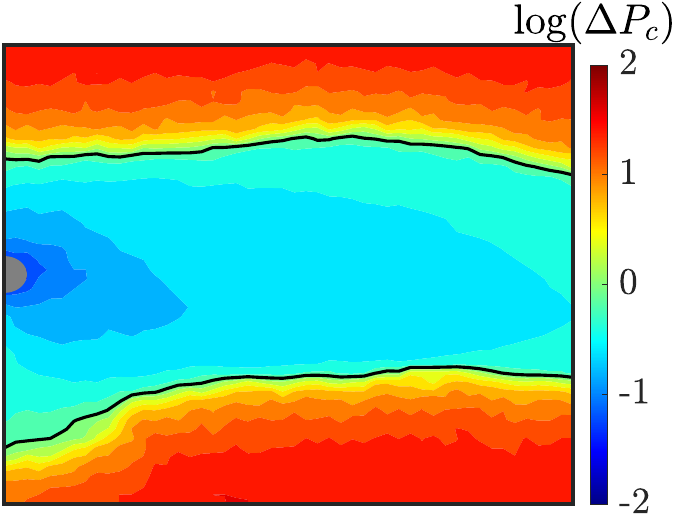}
	\includegraphics[width=0.325\hsize]{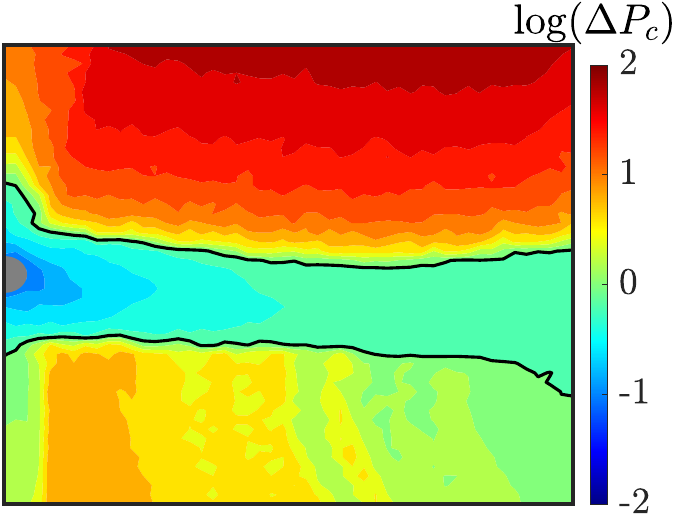}
    
	\caption{Distribution of critical pressure difference for three geometries and the single-perforation case. The black contour line indicates the location where $\Delta P_c = 1$ ($\log(\Delta P_c) = 0$). Perforation is shown by the gray semi-circle.}
	\label{fig:single_perf}
\end{figure*}

We continue the analysis of the single-perforation scenario, where the perforation is located at the middle of the left boundary. This positioning is in order to take advantage of a symmetry condition along $x=0$, that was imposed on the CFD model so as to reduce the size of spatial domain and speed computation. \Cref{fig:single_perf} shows contour maps of the critical pressure difference $\Delta P_c=P_P-P_A$, where $P_P$ is the dimensionless pressure at the perforation and $P_A$ is the pressure required at any point within the domain in order for the fluid to mobilize. In \Cref{fig:single_perf}, three micro-annulus geometries are considered, and the pressure contour maps are plotted for each geometry.

When the cement slurry is injected from the perforation, it tends to move through the wider parts of the micro-annulus. This implies that the pressure $\Delta P_c$ required to drive the cement through thick regions is lower. Considering the first column, we observe that near the perforation, and in the thicker regions around it, the required pressure is low. Given that the vertical direction represents the azimuthal direction, the squeeze cementing operation is successful if no connected void space can be found between the left and right boundaries (i.e., along the axial direction $x$). A pressure difference $\Delta P_c = 1$ (shown by the black contour line), is just sufficient for the cement to penetrate through and effectively seal the domain in the first geometry (left column), but not the second and third. This is evident because, for the second and third geometries, the regions with $\Delta P_c > 1$ connect the left and right boundaries. Therefore, some regions require a remarkably large pressure difference, i.e.~one to two orders of magnitude higher. These regions correspond to narrow parts of the micro-annulus, i.e.~$H \ll 1$, which require large local pressure differences proportional to $1/H \gg 1$.       

\subsection{Multiple perforations}

We now consider how to extend the model to a multi-perforation scenario. In such a case, cement slurries injected from adjacent perforations may meet at locations between the perforations. Indeed this is the desired objective of the squeeze. To study this and for simplicity, we assume that injection pressure is the same at the entry to each perforation. In this case, it follows that there exist boundaries between perforations at which the pressure difference from each adjacent perforation to that boundary location is equal. If point $C$ lies on such a boundary between two perforations $P_1$ and $P_2$, we can conclude that: 
\[ \int_{P_1}^C \frac{\textnormal{d}s_1}{H} = \int_{P_2}^C \frac{\textnormal{d}s_2}{H} , \] 
along two different paths $s_1$ and $s_2$. 

To extend the DW algorithm to a multi-perforation scenario, one approach is to first estimate the equal-pressure boundaries within the domain and then limit the search for the shortest path from each perforation to the region around that perforation, which is surrounded by the equal-pressure boundaries. Although this appears computationally efficient, because the search domain is restricted for each perforation, for complex geometries it is difficult to estimate the equal-pressure boundaries and the regions around each perforation through which the cement slurry can penetrate. 

A simpler approach that we adopt here, is to search the entire domain to create critical pressure maps for each perforation, and then determine the equal-pressure boundaries between perforations. The pressure contour map around each perforation is then naturally limited by these boundaries. Obviously, there is inefficiency in this method, in particular as the number or perforations and size of domain grows. Evidently there are also other ways, e.g.~only compute critical pressures for each perforation within a bounding polygon formed by connecting the locations of the surrounding perforations. For now we focus on the physical result, leaving refinement for more  efficient computation until later.

\begin{figure}
	\centering
	\includegraphics[width=0.39\hsize]{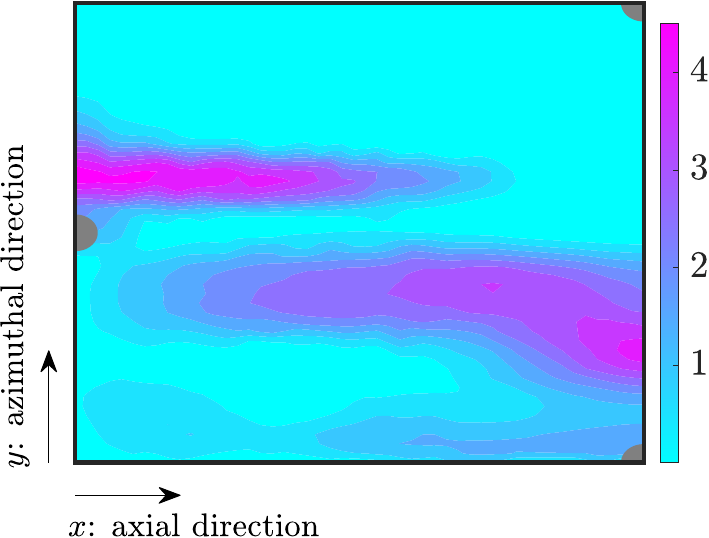} \hspace{0.3cm}
	\includegraphics[width=0.42\hsize]{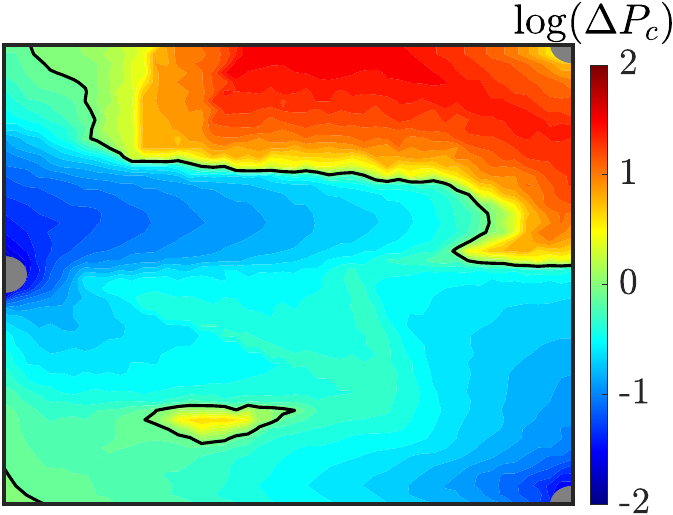}\\ \vspace{0.2cm}

	\caption{Distribution of critical pressure difference for one geometry for a case with three perforations, which are shown by the gray circles. The black contour line indicates the location where $\Delta P_c = 1$ ($\log(\Delta P_c) = 0$). }
	\label{fig:three_perf}
\end{figure}

In \Cref{fig:three_perf}, we extend the DW model to a three-perforation scenario. The perforations are located at the middle of the left boundary and at the corners of the right boundary, as indicated by the gray circles. To build the pressure map for the three-perforation case, we consider the minimum cost of reaching a target point $A$ from the three perforations. This approach is later extended to the multiple-perforation scenario with more than three perforations. Considering the contour map, we observe that the critical pressure is considerably lower around the left and bottom-right perforations than around the top-right perforation. This is because wide gap regions exist near the left and bottom-right perforations, allowing the injected cement slurry to penetrate and fill these regions. In contrast, the region around the top-right perforation is very thin, indicating that a high pressure gradient is required for the cement slurry to penetrate.    

\begin{figure}
	\centering
	\includegraphics[width=0.23\hsize]{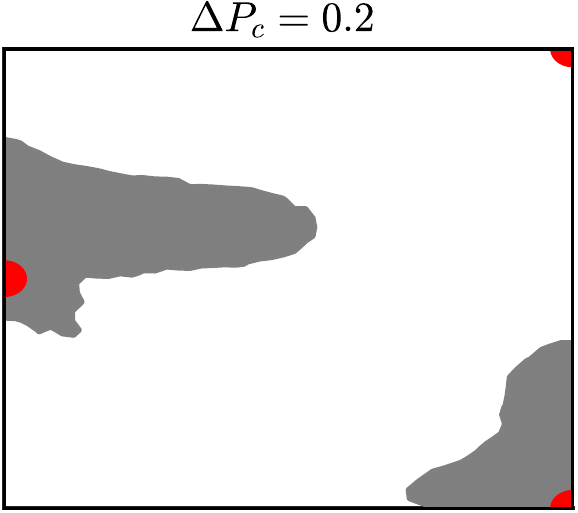}
	\includegraphics[width=0.23\hsize]{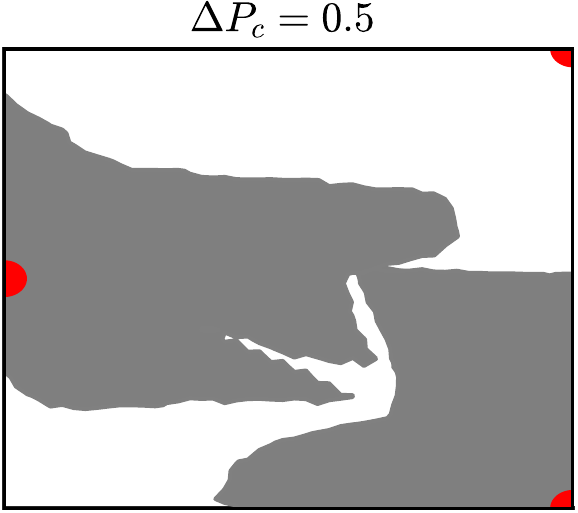}
	\includegraphics[width=0.23\hsize]{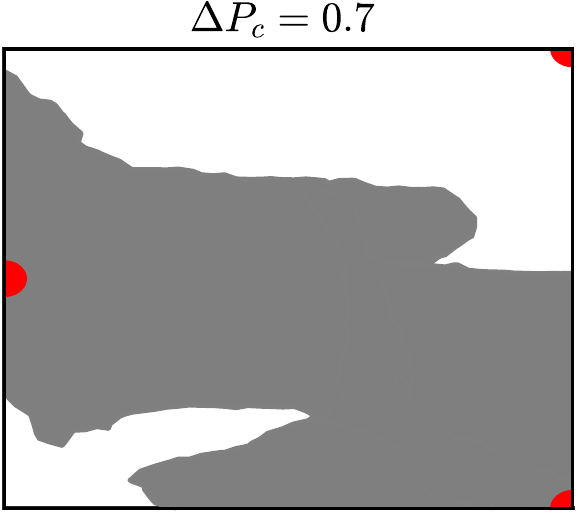}
	\includegraphics[width=0.23\hsize]{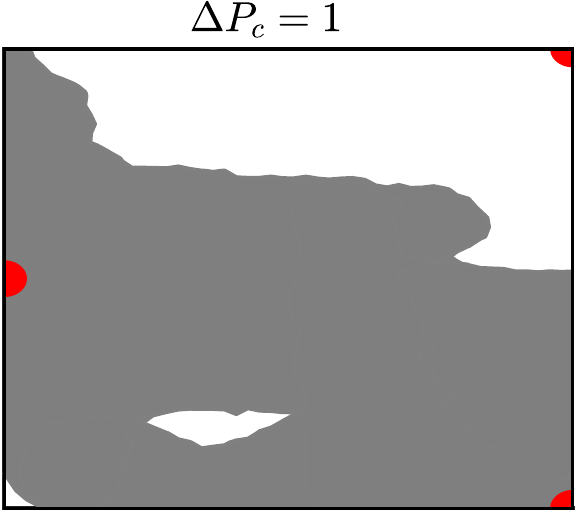}
	\caption{Cement penetration pattern for four values of critical pressure difference for a case with three perforations, which are shown by the red circles. Regions filled by the cement slurry are shown in gray. The micro-annulus geometry is shown in \Cref{fig:three_perf}.}
	\label{fig:three_perf_filling}
\end{figure}

As discussed earlier, using the pressure contour maps, we can estimate the filled volume of cement slurry at a fixed pressure gradient. \Cref{fig:three_perf} indicates that with a pressure difference $\Delta P_c = 1 $ (shown by the black contour line), the cement slurry can fill most of the micro-annulus while leaving no horizontal leakage pathway, thus, effectively sealing the micro-annulus. In \Cref{fig:three_perf_filling}, we plot the area filled by cement at four fixed pressure drops $\Delta P_c=0.2, \,0.5,\,0.7,\,1$. This figure corresponds to \Cref{fig:three_perf}, where the pressure contour maps are shown. For example, in the left panel, we identify the points where $\Delta P_c=0.2$ in \Cref{fig:three_perf} and connect them to form a boundary line. This boundary represents the cement-stoppage location; thus, the region between this boundary and the adjacent perforation is filled with cement slurry. This is illustrated in \Cref{fig:three_perf_filling}: for all $\Delta P_c$ plotted, the cement slurry penetrates only from the left and bottom-right perforations into the micro-annulus. It also indicates that these pressure gradients are not sufficient for injection from the top-right perforation. This physical behavior is also evident in \Cref{fig:three_perf}, where, for example, the contour lines for $\Delta P_c=0.2$ move closer to the perforations and enclose a smaller region. As shown in \Cref{fig:three_perf_filling}, the pressure differences $\Delta P_c = 0.2$, $\Delta P_c = 0.5$ and $\Delta P_c = 0.7$ leave connected void space (white region) between the left and right boundaries, thus, gas can leak along the wellbore axial direction and the operation is not successful. However, at $\Delta P_c = 1$, the azimuthal direction is effectively sealed, and there is no connected void space along the wellbore axis, meaning that the operation was successful.

We note that, within the DW model, we cannot predict what happens after cement slurries injected from different perforations meet. In such cases, we assume that they merge without introducing additional effects on the penetration mechanism, i.e.~we neglect the flow dynamics of the cement slurry and how that will later affect the pressure field.

\begin{figure}
	\centering
	\includegraphics[width=0.32\hsize]{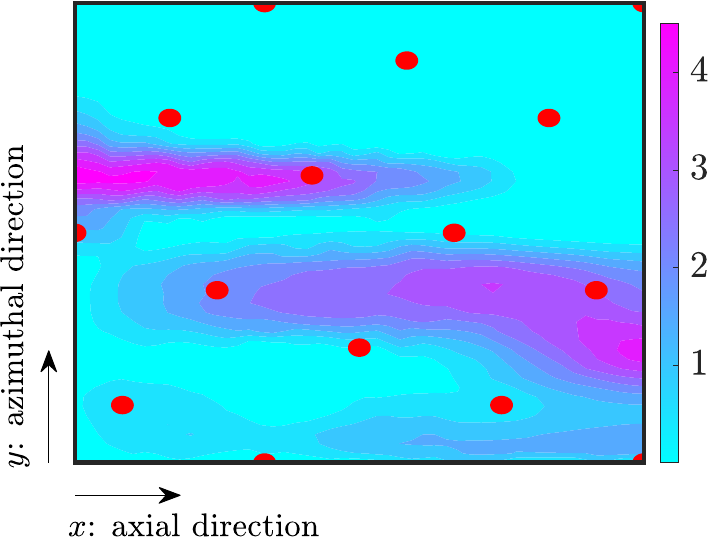}
	\includegraphics[width=0.31\hsize]{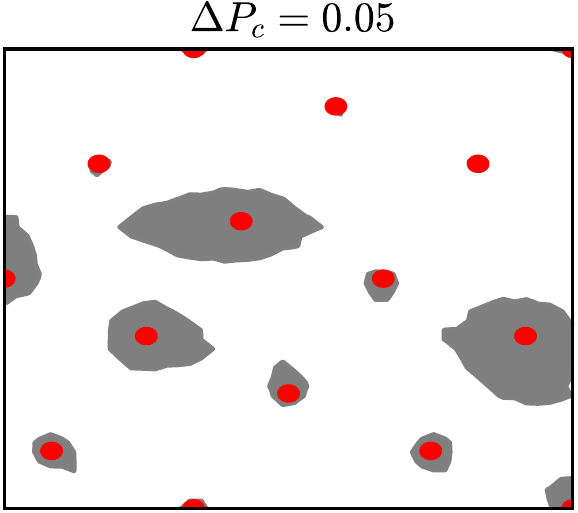}  \vspace{0.2cm}
	\includegraphics[width=0.31\hsize]{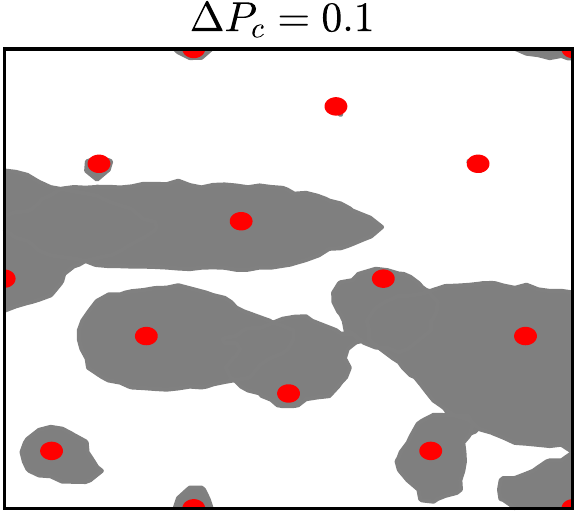}\\
	\includegraphics[width=0.31\hsize]{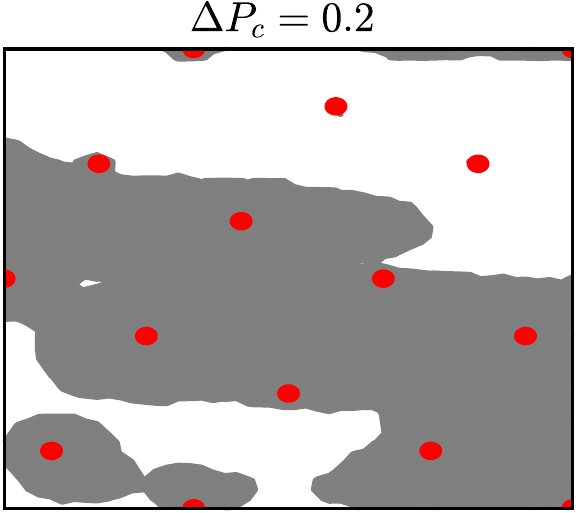} 
	\includegraphics[width=0.31\hsize]{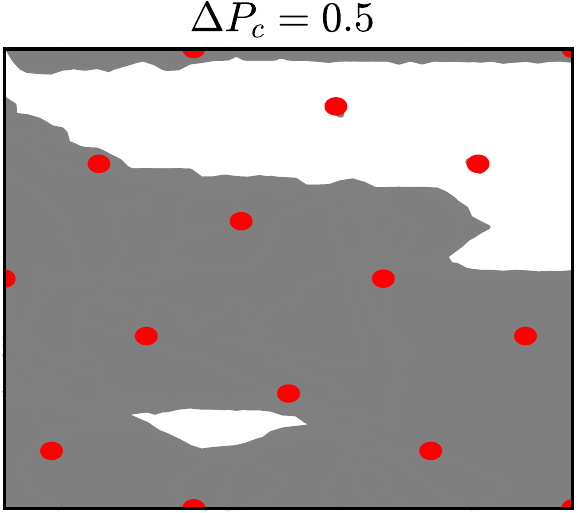} 
	\includegraphics[width=0.31\hsize]{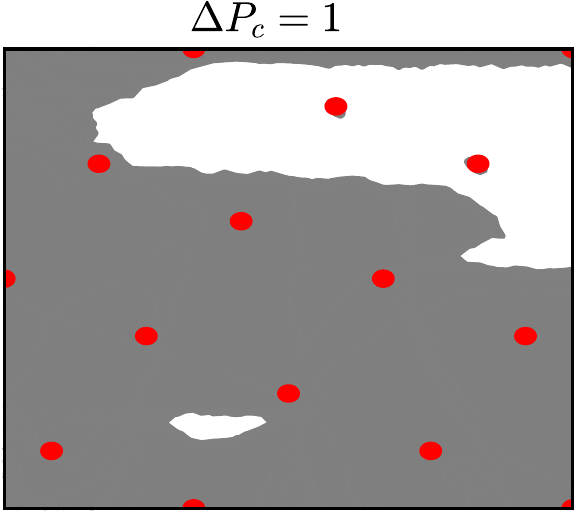} 
	\caption{Cement penetration pattern at five pressure differences ($\Delta P_c$ values) for a case with 12 perforations and periodic boundaries. Perforations are shown by the red circles. Regions filled by the cement slurry are shown in gray.}
	\label{fig:multi_perf_filling_periodic}
\end{figure}

\begin{figure}
	\centering
	\includegraphics[width=0.32\hsize]{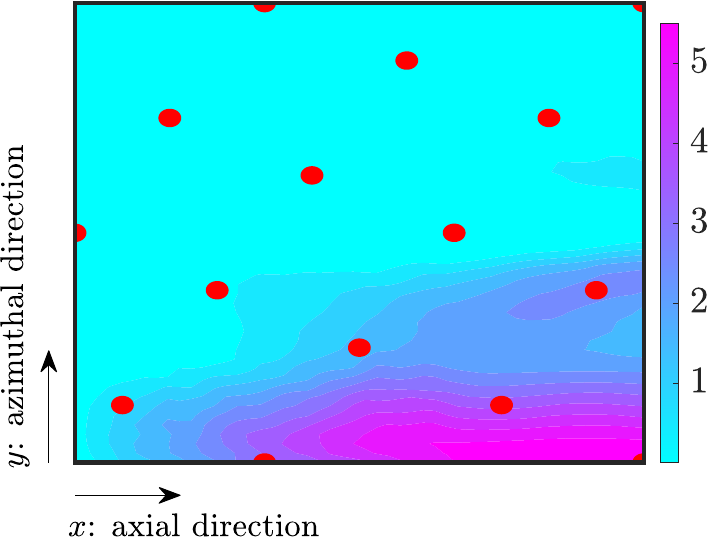}
    \includegraphics[width=0.31\hsize]{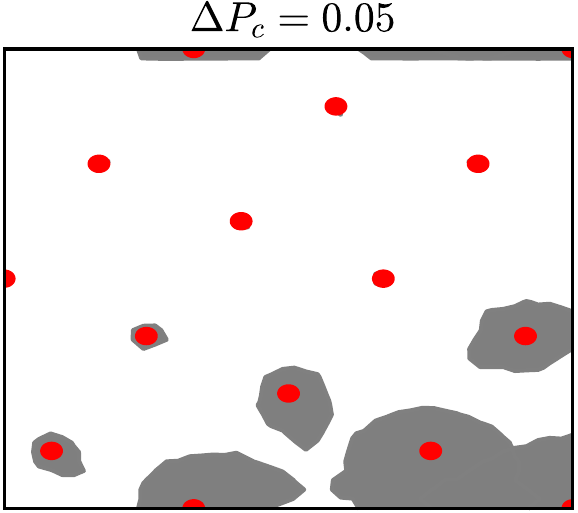}  \vspace{0.2cm}
    \includegraphics[width=0.31\hsize]{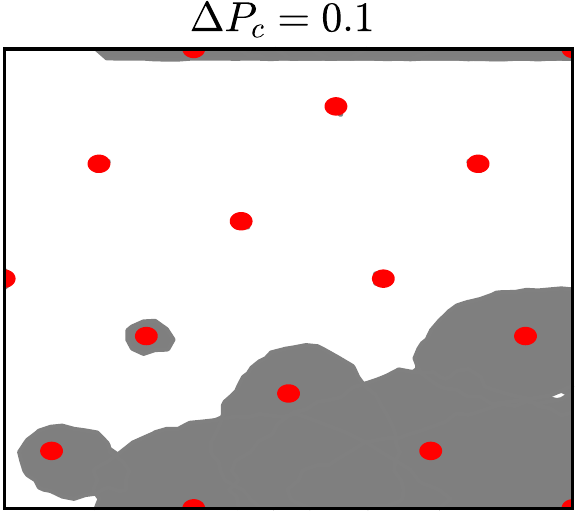}\\
    \includegraphics[width=0.31\hsize]{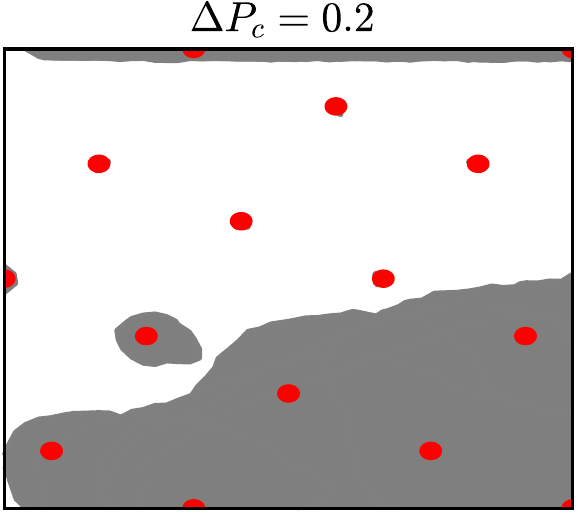} 
    \includegraphics[width=0.31\hsize]{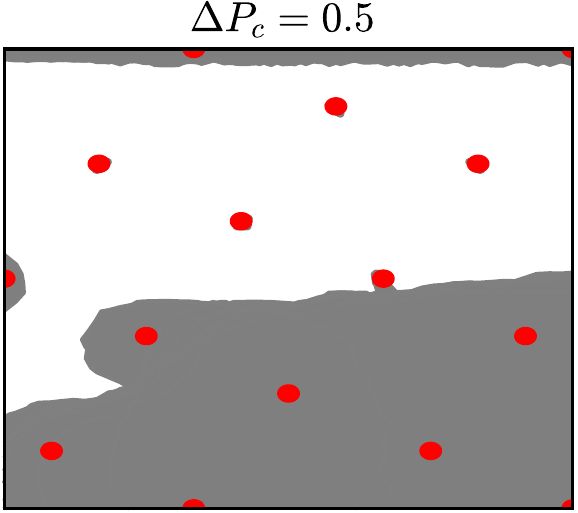} 
    \includegraphics[width=0.31\hsize]{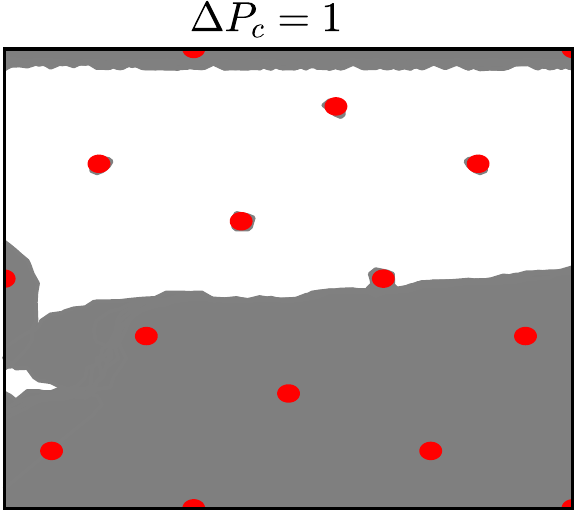} 
	\caption{Cement penetration pattern at five pressure differences ($\Delta P_c$ values) for a case with 12 perforations and periodic boundaries. Perforations are shown by the red circles. Regions filled by the cement slurry are shown in gray.}
	\label{fig:multi_perf_filling2_periodic}
\end{figure}

Now, let us focus on a more practical squeeze-cementing operation. As discussed earlier, a typical operation uses a helical pattern of perforations, as shown in \Cref{fig:perforation_pattern}. The unwrapped micro-annulus geometry is periodic in the azimuthal direction. In addition, any leakage is expected to occur from the left boundary to the right boundary (i.e., through the axial direction). As discussed earlier, such leakage occurs when a void space in the micro-annulus remains connected from the left boundary to the right. Therefore, effective sealing by the cement slurry should not leave any connected void space. In the next figures, we plot the region filled by the cement slurry for a typical helical perforation pattern with 12 perforations. In \Cref{fig:multi_perf_filling_periodic} and \Cref{fig:multi_perf_filling2_periodic}, we extend the DW algorithm to the practical multi-perforation scenario and also account for this periodicity.
  
In \Cref{fig:multi_perf_filling_periodic} and \Cref{fig:multi_perf_filling2_periodic}, we present the filling patterns for a multi-perforation scenario with periodic bottom and top boundaries. Here, we extend the DW algorithm to account for the azimuthal periodicity of the micro-annulus. To do so, we implement the DW algorithm over three periods of the micro-annulus, i.e. a domain $0 \le \hat x \le \hat L$ and $0 \le \hat y \le 3\hat W$, where the micro-annulus geometry repeats every $\hat W$. We then plot the results for the middle period, $\hat W \le \hat y \le 2\hat W$. This ensures that the periodic conditions at the bottom and top boundaries are satisfied. The filling patterns in \Cref{fig:multi_perf_filling_periodic} and \Cref{fig:multi_perf_filling2_periodic} follow the previous results: the cement slurry penetrates mainly through the thick regions, and the filled volume increases with injection pressure. In addition, we observe periodic filling near the bottom and top boundaries, as expected for a squeeze cementing operation. In \Cref{fig:multi_perf_filling_periodic}, at $\Delta P_c=1$, any leakage path is blocked by the cement slurry, as there is no remaining connected void space. However, at other shown values of $\Delta P_c$, leakage may still occur because the cement slurry does not completely isolate the void spaces between the left and right boundaries. In contrast, in \Cref{fig:multi_perf_filling2_periodic}, there is a large connected void between the left and right boundaries at $\Delta P_c=1$, meaning that higher pressures are required to seal this micro-annulus.
       
\begin{figure}
	\centering
	\includegraphics[width=0.32\hsize]{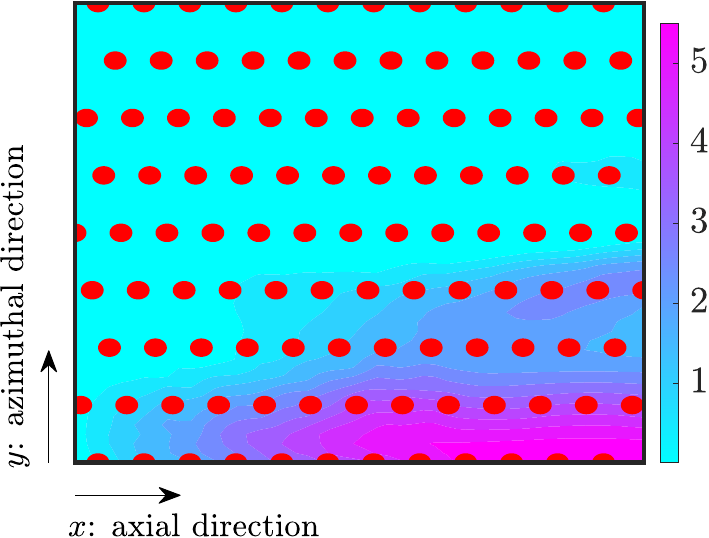}
	\includegraphics[width=0.31\hsize]{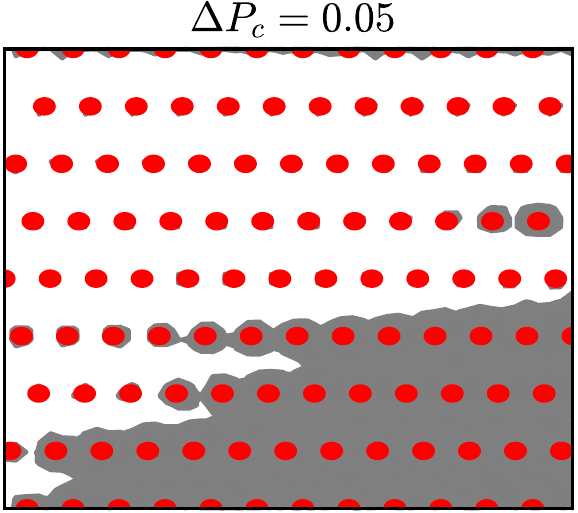}  \vspace{0.2cm}
	\includegraphics[width=0.31\hsize]{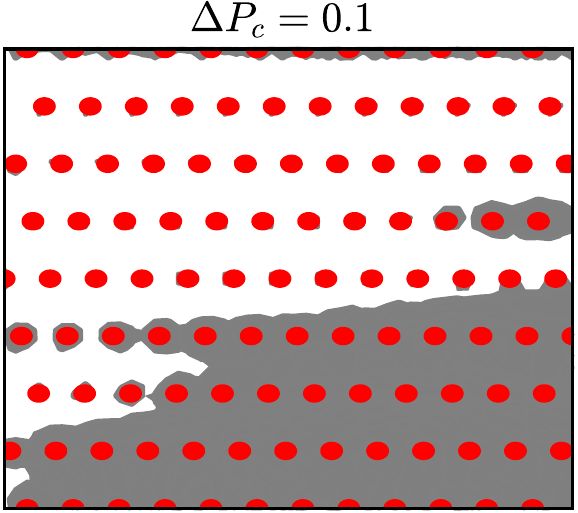}\\
	\includegraphics[width=0.31\hsize]{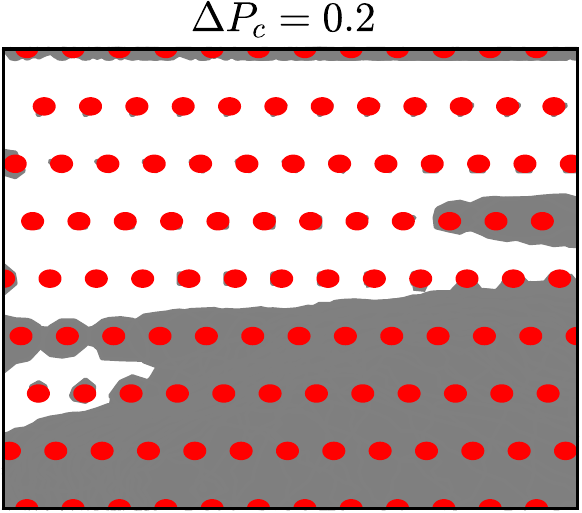} 
	\includegraphics[width=0.31\hsize]{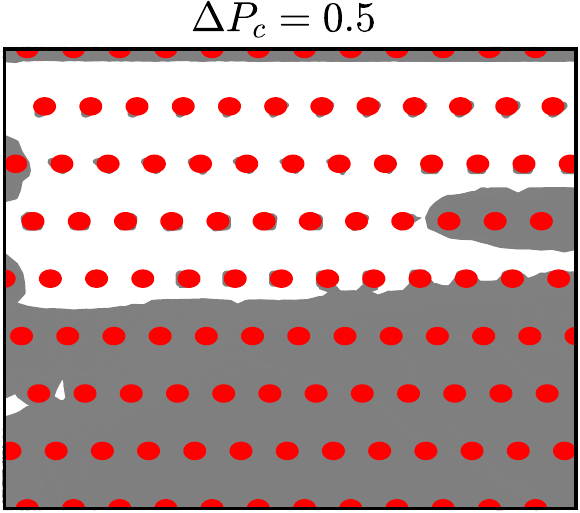} 
	\includegraphics[width=0.31\hsize]{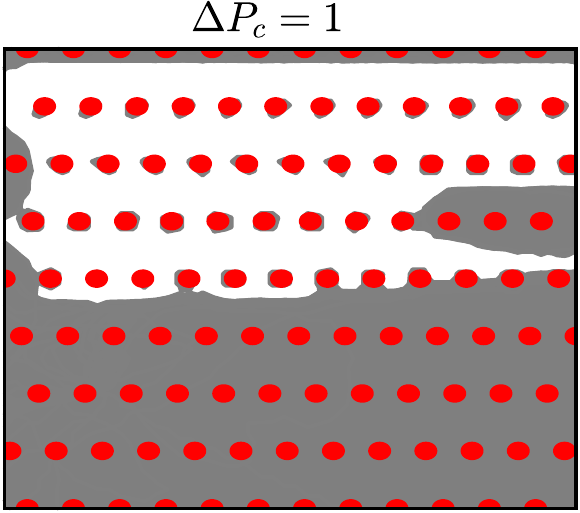} 
	\caption{Cement penetration pattern at five pressure differences ($\Delta P_c$ values) for a case with 100 perforations and periodic boundaries. Perforations are shown by the red circles. Regions filled by the cement slurry are shown in gray.}
	\label{fig:multi_perf_100perf_filling2_periodic}
\end{figure}

Now, let us assess whether increasing the number of perforations can help seal the geometry shown in \Cref{fig:multi_perf_filling2_periodic}. To do so, in \Cref{fig:multi_perf_100perf_filling2_periodic}, we use a very large number of perforations (100) to seal the same micro-annulus. We preserve a similar helical pattern, but with a different angle relative to the axial direction to accommodate 100 perforations. The results indicate that, at small pressure differences, adding more perforations is helpful in regions with moderate gap thickness, where the cement slurry can penetrate more easily. However, even at the large pressure difference $\Delta P_c=1$, using more perforations cannot remedy the upper region of the micro-annulus, where the gap size is extremely small. In other words, although a larger volume of the micro-annulus is filled with cement slurry at $\Delta P_c=1$ when using 100 perforations, a connected void space remains between the left and right boundaries, and the operation is unsuccessful. The above findings highlight the significant role of the micro-annulus geometry in determining the success or failure of a squeeze cementing operation.

\subsection{Squeeze cementing performance metrics}

In this section, three complementary quantities are used to characterize the performance of the squeeze cementing operation. The first quantity describes the least slurry penetration distance from a perforation. This distance is normalized by half of the maximum spacing, $D$, between adjacent perforations:
\begin{equation}
	R_{\min} = \frac{2R_{d,\min}}{D}.
	\label{eq:R_min}
\end{equation}
Here $R_{d,\min}$ is the shortest distance between the perforation and the boundary of the slurry-filled region. A value of $R_{\min}\approx 1$ indicates that the minimum penetration distance is approximately $D/2$, which is the distance required for the slurry fronts from adjacent perforations to meet.

The second quantity represents the fraction of micro-annulus volume that remains unfilled after the cement slurry is injected:
\begin{equation}
	H_{1,\mathrm{void}} =
	\frac{
		\displaystyle
		\int_A H(x,y)\left[1-c(x,y)\right]
		\, \mathrm{d}x \, \mathrm{d}y
	}{
		\displaystyle
		\int_A H(x,y)
		\, \mathrm{d}x \, \mathrm{d}y}
	\in [0,1].
	\label{eq:H1_void}
\end{equation}
where $A$ is the area of the representative geometry, and $c(x,y)$ describes slurry filling. Specifically, $c=1$ corresponds to a region filled with cement slurry, whereas $c=0$ represents an unfilled region. Thus, $H_{1,\mathrm{void}}=0$ corresponds to complete volumetric filling, while $H_{1,\mathrm{void}}=1$ indicates that no part of the micro-annulus volume has been filled.

The third quantity estimates the remaining leakage capacity of the micro-annulus. Assuming that the leakage fluids are Newtonian, i.e.~a reservoir gas or light oil seepage, the local areal flow rate scales with the cube of the gap thickness. Therefore, for this metric the unfilled gap is weighted by $H^3(x,y)$:
\begin{equation}
	H_{3,\mathrm{void}} = 
	\frac{
		\displaystyle
		\int_A
			H^3(x,y) \left[1-c(x,y)\right]^{3}
		\, \mathrm{d}x \, \mathrm{d}y
	}{
		\displaystyle
		\int_A H^{3}(x,y)
		\, \mathrm{d}x \, \mathrm{d}y	}	\in [0,1].
	\label{eq:H3_void}
\end{equation}
Consequently, a successful squeeze operation is generally associated with a large value of $R_{\min}$ and small values of $H_{1,\mathrm{void}}$ and $H_{3,\mathrm{void}}$.

In this section, we intend to study the probability distributions ($P_i$) of $R_{\min}$, $H_{1,\mathrm{void}}$, and $H_{3,\mathrm{void}}$ to evaluate the performance of the squeeze cementing operation. To do so, we consider four cases: a single-perforation scenario and multi-perforation scenarios with 12, 24, and 36 perforations. We rely solely on the DW model while taking into account periodicity in the azimuthal direction. The first question is how many geometries are required to ensure that the calculated means and standard deviations of $R_{\min}$, $H_{1,\mathrm{void}}$, and $H_{3,\mathrm{void}}$ are invariant. This step is necessary to determine the number $N$ of micro-annulus geometries sufficient for our probability distribution analysis. We define the cumulative mean and standard deviation of a random variable $X$ as follows:

\begin{equation}
{\bar X_n} = \frac{1}{n} \Sigma_{i=1}^n {X_i}, \quad \quad n=1,\,2,...,N, 
	\label{eq:cum_mean}
\end{equation}
\begin{equation}
	{X^\prime_n} = \sqrt{\frac{1}{n-1} \Sigma_{i=1}^n (X_i-\bar X_n)^2}, \quad \quad n=2,\,3,...,N, 
	\label{eq:cum_sd}
\end{equation}
where $N$ is the number of samples required to ensure that the mean and standard deviation are invariant.

\begin{figure}
	\centering
	\includegraphics[width=\hsize]{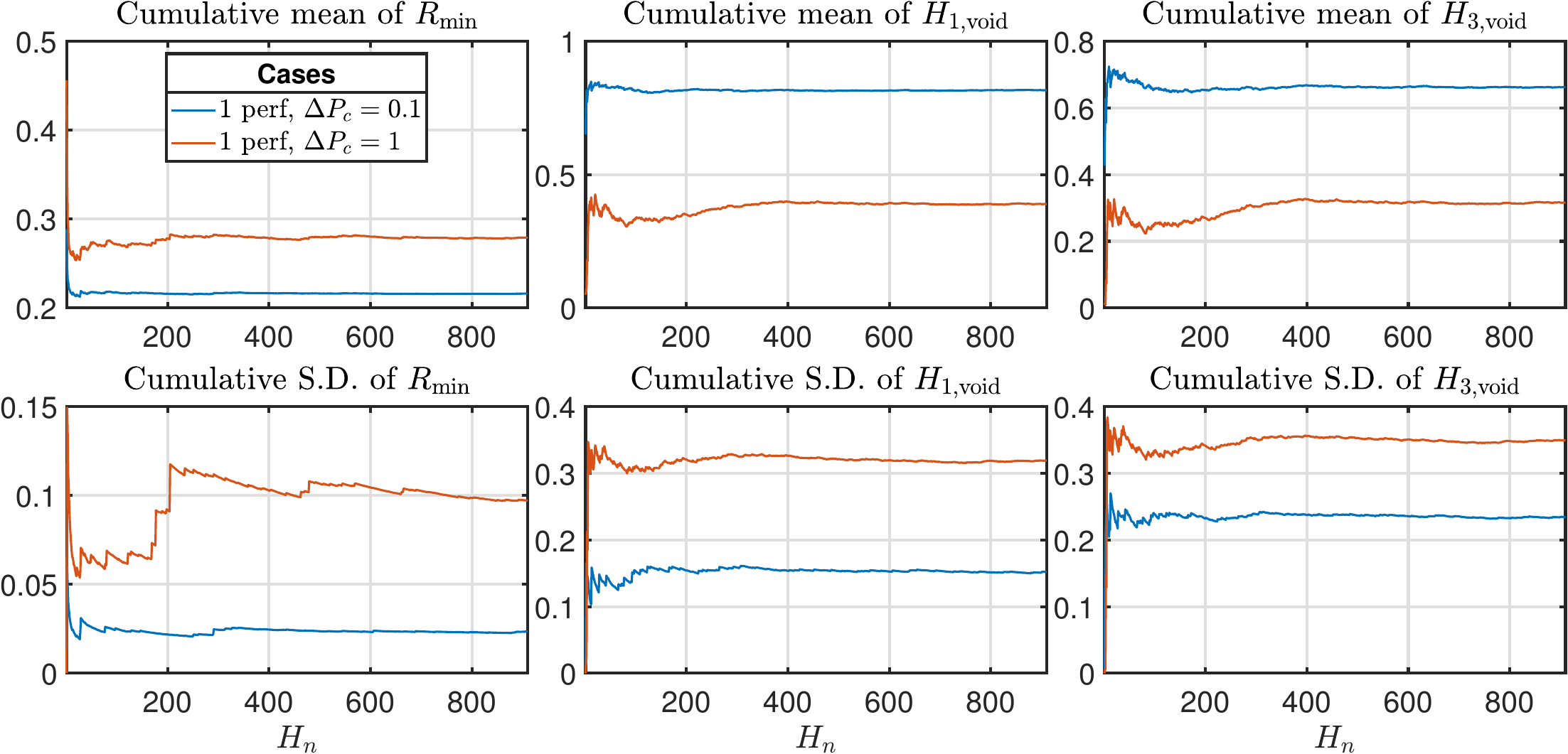}\vspace{0.2cm}
	\caption{Cumulative mean and standard deviation (S.D.) of $R_{min}$, $H_{1,void}$ and $H_{3,void}$ calculated from the results for about 900 geometries ($H_n$ in $x$ axis) and the one perforation scenario at $\Delta P_c=0.1$ and $\Delta P_c=1$.}
	\label{fig:1perf_cumulative_metrics}
\end{figure}

In \Cref{fig:1perf_cumulative_metrics}, the cumulative means and standard deviations versus the geometry number ($H_n$) for the single-perforation scenario are plotted at two pressure differences, $\Delta P_c =0.1$ and $\Delta P_c =1$. To plot this figure, a total of 910 geometries are used. The results show that the means and standard deviations change only slightly after $\approx$300 geometries, implying that the 910 geometries used are more than sufficient for developing the probability analysis. In addition, the one-order-of-magnitude increase in the pressure difference from $\Delta P_c =0.1$ to $\Delta P_c =1$ increases the mean value of $R_{\min}$ while decreasing the means of $H_{1,\mathrm{void}}$ and $H_{3,\mathrm{void}}$ by a factor of 0.5. Regarding the standard deviations, the increase in pressure difference generally causes an increase in their values, which is associated with more significant penetration of the cement slurry when the perforation region is thick, while penetration from the perforation located in a thin region remains very small or absent. We should recall that, in the single-perforation scenario, the perforation location is fixed at $\hat{x} = 0$ and $\hat{y} = \hat{W}/2$ (i.e. $x = 0$ and $y = 0.5$).

\begin{figure}
	\centering
	\includegraphics[width=\hsize]{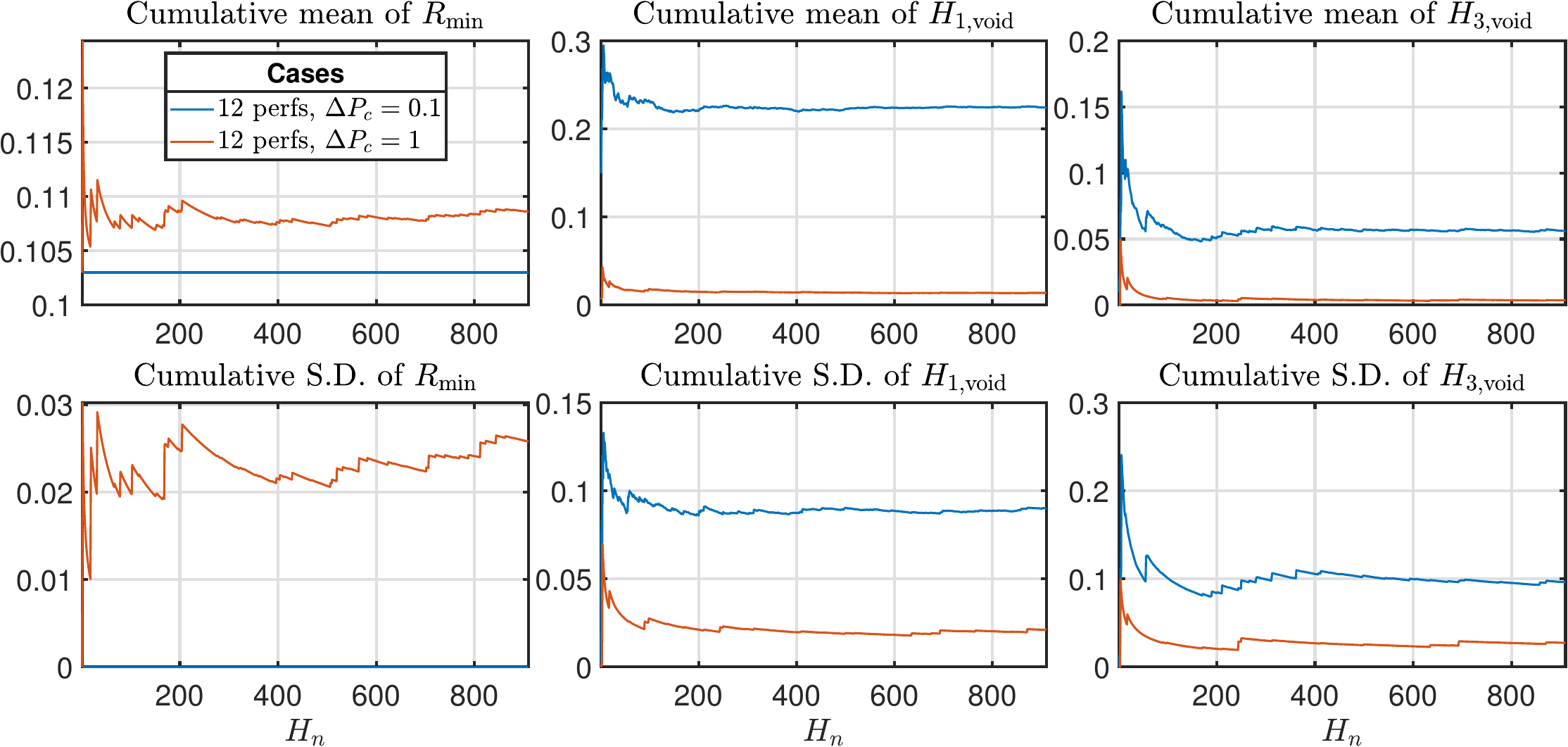}\vspace{0.2cm}
	\caption{Cumulative mean and standard deviation (S.D.) of $R_{min}$, $H_{1,void}$ and $H_{3,void}$ calculated from the results for 910 geometries ($H_n$ in $x$ axis) and the 12 perforations pattern scenario at $\Delta P_c=0.1$ and $\Delta P_c=1$.}
	\label{fig:12perf_cumulative_metrics}
\end{figure}

In \Cref{fig:12perf_cumulative_metrics}, an analysis similar to that in \Cref{fig:1perf_cumulative_metrics} is developed, but for the 12-perforation scenario with the helical pattern shown in \Cref{fig:perforation_pattern}. Again the 910 geometries used are sufficient to achieve invariant means and standard deviations, although $R_{\min}$ appears more sensitive. At the smallest pressure difference $\Delta P_c = 0.1$, the $R_{\min}$ values remain unchanged, meaning that the pressure is insufficient for the cement slurry to penetrate the thin regions, and the calculated $R_{\min}$ is most likely associated with the first step in the DW algorithm. With an increase in pressure difference, the cement slurry penetrates farther into the thin regions than the distance associated with the first walk, causing some variation in $R_{\min}$ and hence non-zero standard deviations. Regarding $H_{1,\mathrm{void}}$ and $H_{3,\mathrm{void}}$, the first observation is that the means and standard deviations of these metrics  decrease remarkably in the multi-perforation scenario with 12 perforations compared with the single-perforation case. In addition, in the case with 12 perforations, the one-order-of-magnitude increase in pressure difference can lead to a 5–10-fold decrease in the mean and standard deviation values of $H_{1,\mathrm{void}}$ and $H_{3,\mathrm{void}}$. This means that the multi-perforation design is remarkably effective in improving the performance of the squeeze cementing operation, as is indeed practiced in the field.

\begin{figure}
	\centering
	\includegraphics[width=\hsize]{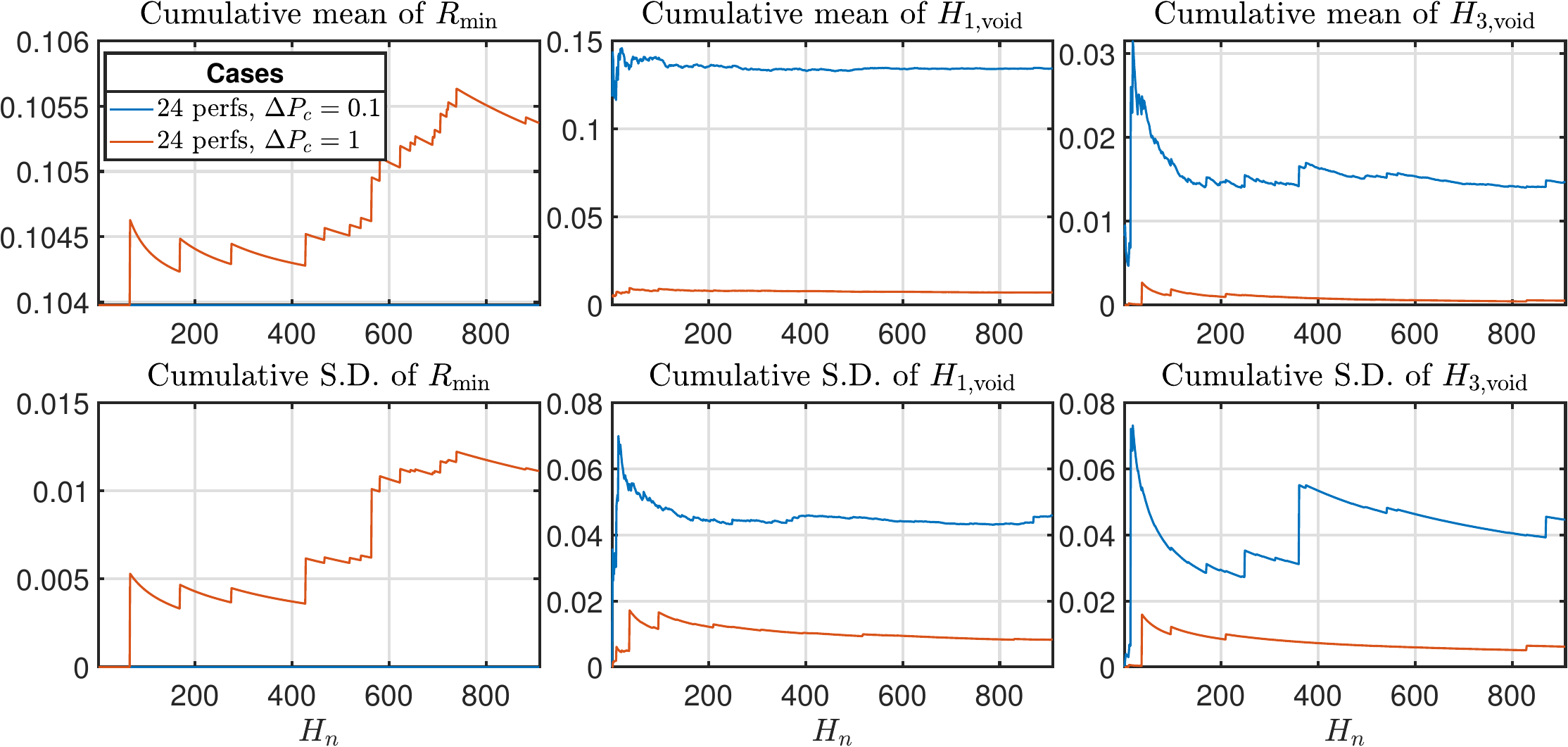}\vspace{0.2cm}
	\caption{Cumulative mean and standard deviation (S.D.) of $R_{min}$, $H_{1,void}$ and $H_{3,void}$ calculated from the results for 910 geometries ($H_n$ in $x$ axis) and the 24 perforations pattern scenario at $\Delta P_c=0.1$ and $\Delta P_c=1$.}
	\label{fig:24perf_cumulative_metrics}
\end{figure}

\begin{figure}
	\centering
	\includegraphics[width=\hsize]{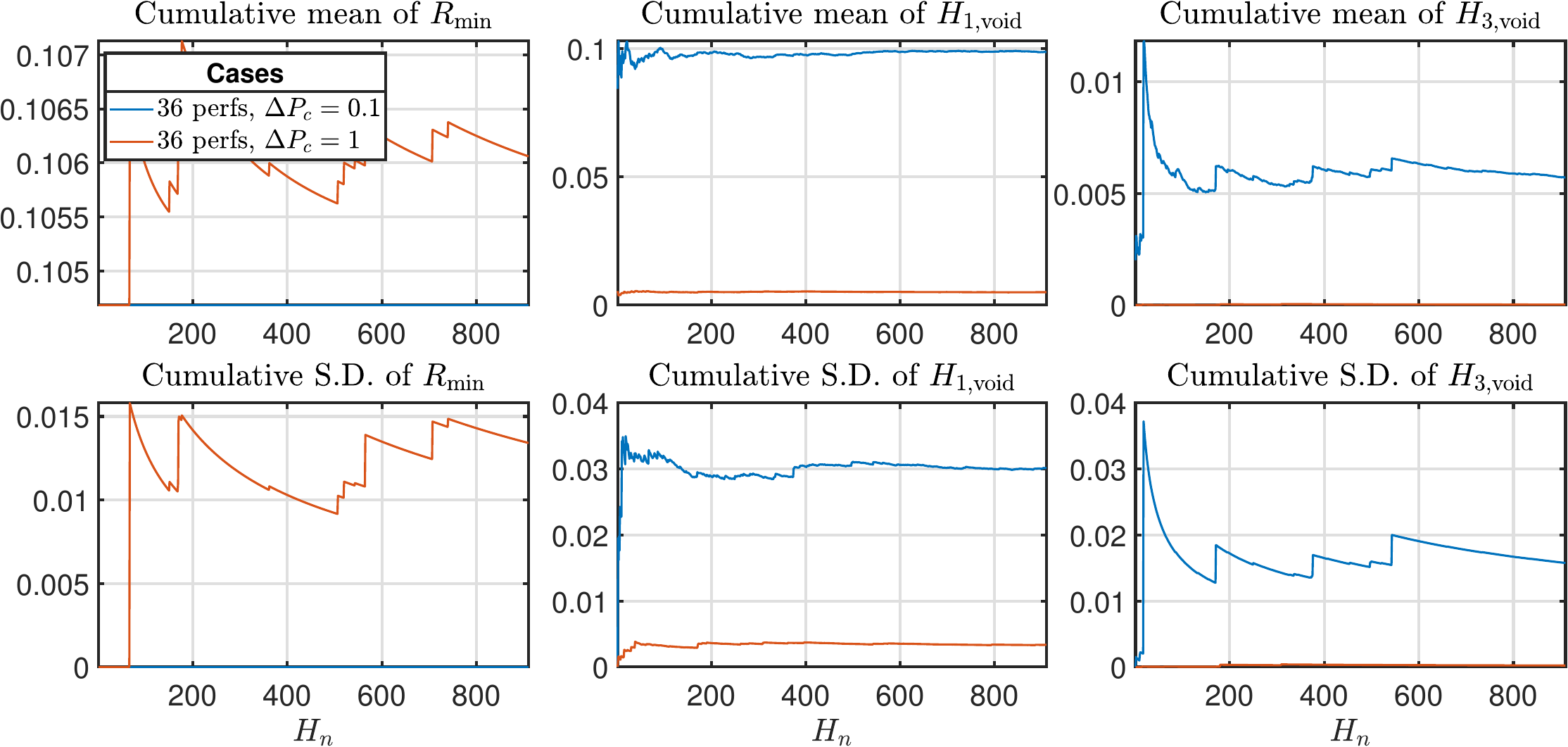}\vspace{0.2cm}
	\caption{Cumulative mean and standard deviation (S.D.) of $R_{min}$, $H_{1,void}$ and $H_{3,void}$ calculated from the results for 910 geometries ($H_n$ in $x$ axis) and the 36 perforations pattern scenario at $\Delta P_c=0.1$ and $\Delta P_c=1$.}
	\label{fig:36perf_cumulative_metrics}
\end{figure}

With a further increase in the number of perforations in \Cref{fig:24perf_cumulative_metrics} and \Cref{fig:36perf_cumulative_metrics}, results similar to those for the case with 12 perforations are obtained, with the following general trends: the mean and standard deviation values of $H_{1,\mathrm{void}}$ and $H_{3,\mathrm{void}}$ continuously decrease, while the increase in pressure difference more significantly reduces $H_{1,\mathrm{void}}$ and $H_{3,\mathrm{void}}$. However, the mean and standard deviation values of $R_{\min}$ and $H_{3,\mathrm{void}}$ appear more sensitive to the number of geometries used than those of $H_{1,\mathrm{void}}$. 

The sensitivity of the mean and standard deviation of $R_{\min}$ to the number of geometries used in the multi-perforation scenario is due to the fact that, in these cases, the $R_{\min}$ values are associated with thin regions where the penetration of the cement slurry is generally insignificant and only small values of $R_{\min}$ are attainable. The large deviations  in both cases appear to be caused by a few individual outlier distributions, since for example the cumulative mean of $H_{1,\mathrm{void}}$ and $H_{3,\mathrm{void}}$nis becoming very small for the larger number of perforations.

\begin{figure}
	\centering
	\includegraphics[width=\hsize]{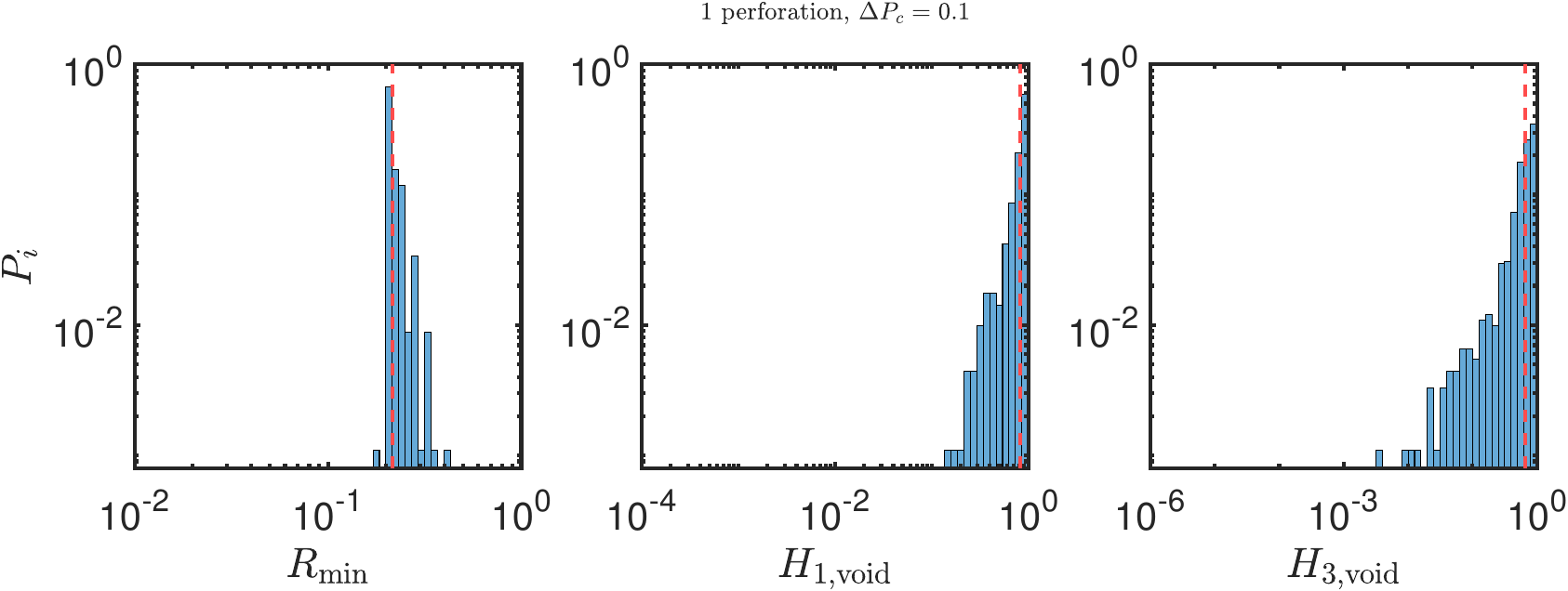}\vspace{0.2cm}
	\includegraphics[width=\hsize]{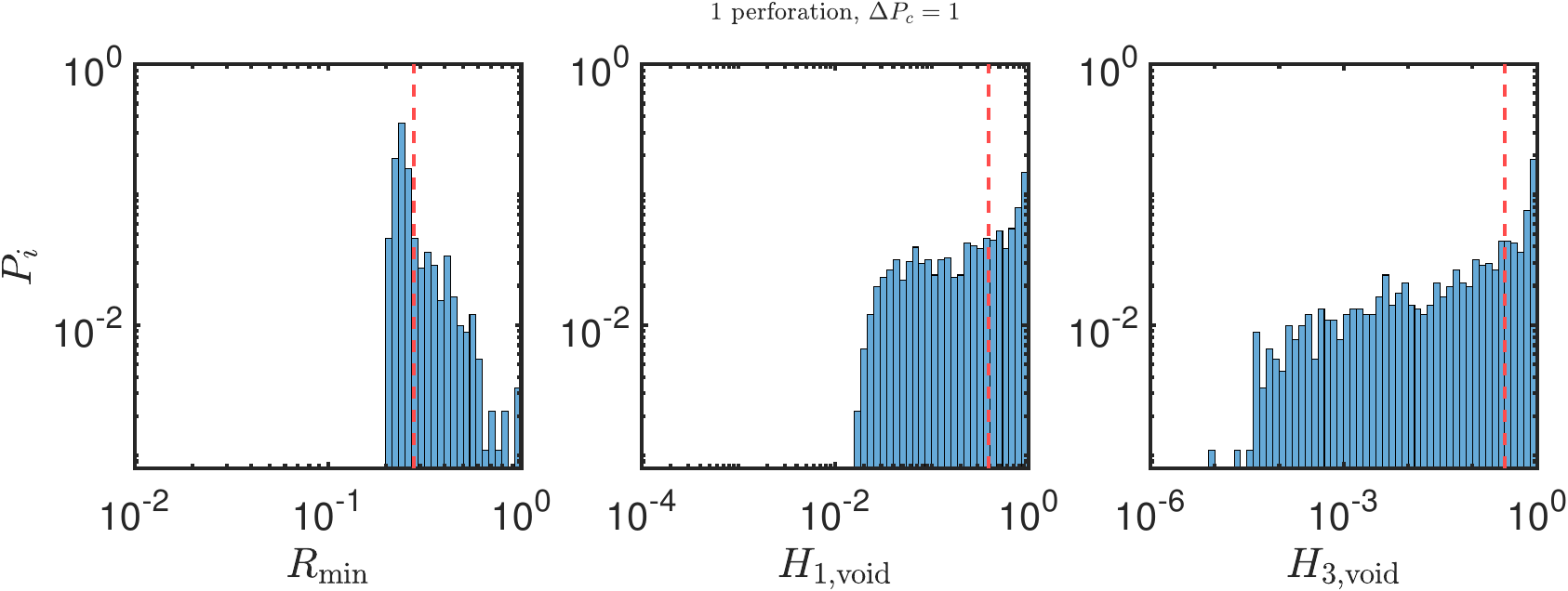}
	\caption{Probability of $R_{min}$, $H_{1,void}$ and $H_{3,void}$ calculated from the results for 910 geometries and the one perforation scenario at $\Delta P_c=0.1$ and $\Delta P_c=1$.}
	\label{fig:1perf_probability}
\end{figure}

In \Cref{fig:1perf_probability}, we present the probability distributions of $R_{min}$, $H_{1,void}$, and $H_{3,void}$ for the single-perforation scenario at two pressure differences, $\Delta P_c = 0.1$ and $\Delta P_c = 1$, using 910 geometries. At $\Delta P_c = 0.1$, squeeze cementing is ineffective, with an average $R_{min}$ of approximately 0.2. This is also evident from the significant probabilities of large $H_{1,void}$ and $H_{3,void}$ values. With an increase in the pressure difference (lower row), the distribution of $R_{min}$ broadens, making a wider range of $R_{min}$ values probable, while its average reaches around 0.3. This indicates better performance, as also evident from the $H_{1,void}$ and $H_{3,void}$ distributions, which show the possibility of reaching smaller values and decreased averages. Overall, this figure indicates that the single-perforation design does not perform well in squeeze cementing, since the average $H_{3,void}$ remains approximately 0.3 even at the large pressure difference $\Delta P_c = 1$. Indeed, an average $H_{3,void}$ of 0.3 may imply significant leakage, since $30\%$ of the volume remains unfilled by the cement.

\begin{figure}
	\centering
	\includegraphics[width=\hsize]{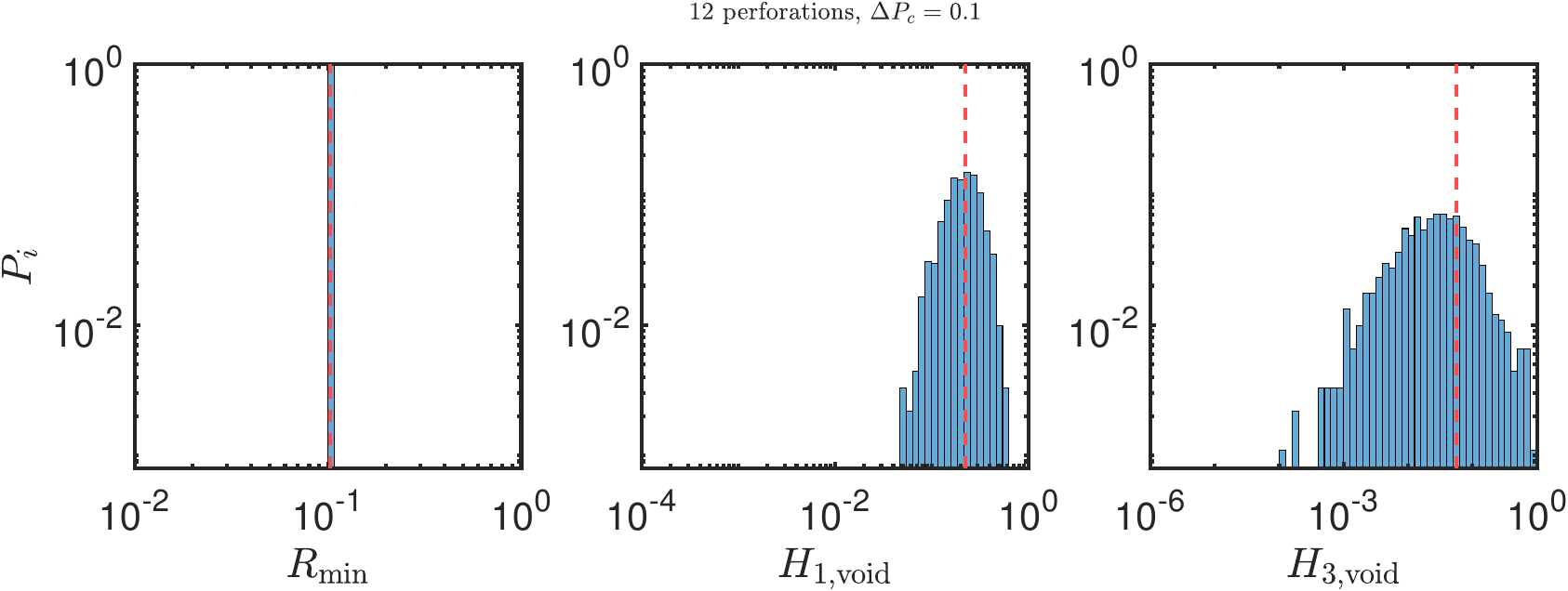}\vspace{0.2cm}
	\includegraphics[width=\hsize]{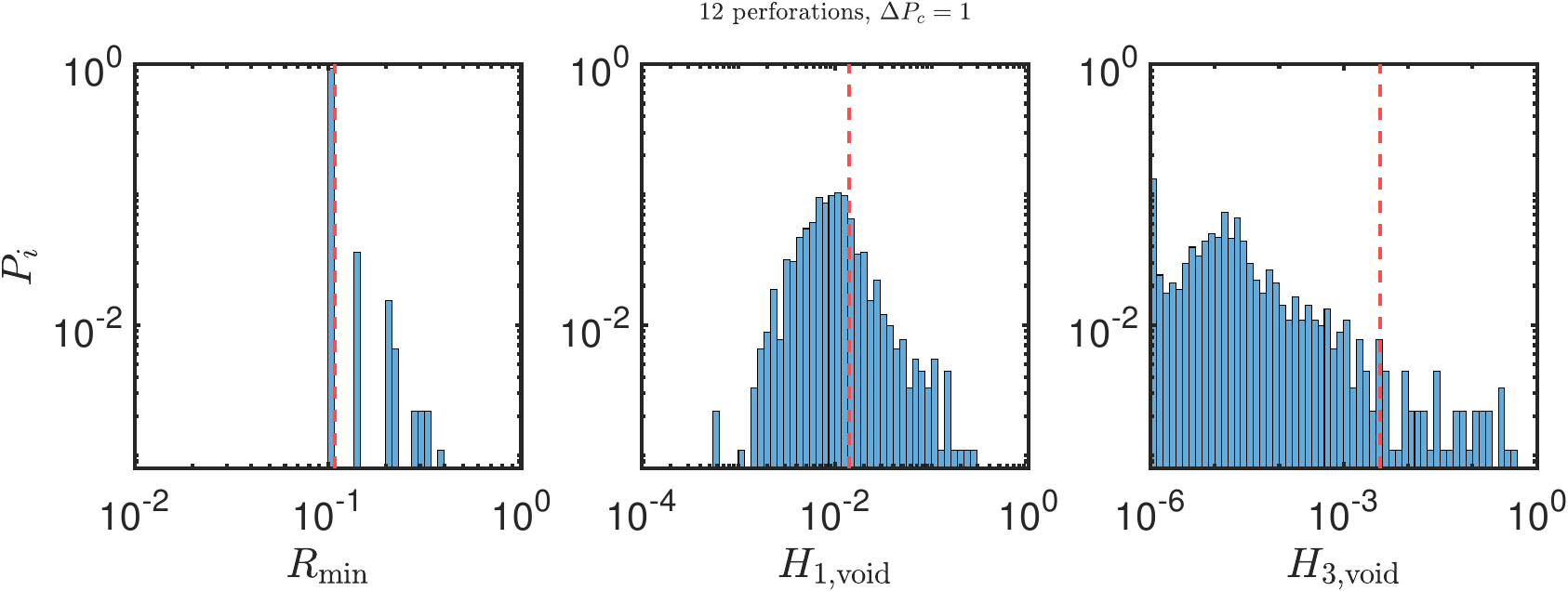}
	\caption{Probability of $R_{min}$, $H_{1,void}$ and $H_{3,void}$ calculated from the results for 910 geometries and the 12 perforations pattern scenario at $\Delta P_c=0.1$ and $\Delta P_c=1$.}
	\label{fig:12perf_probability}
\end{figure}

In \Cref{fig:12perf_probability}, we study the probability distributions of $R_{min}$, $H_{1,void}$, and $H_{3,void}$ for a multi-perforation scenario with 12 perforations, considering two pressure differences and using 910 geometries. Considering the upper row with $\Delta P_c = 0.1$, the $R_{min}$ distribution only shows one blue column, meaning that the attainable values of $R_{min}$ were extremely limited. This is not surprising, because in the multi-perforation scenario there is a high chance of having a perforation in the thin regions, where the cement slurry penetration is insignificant and limited to a few values determined by the grid and the walk size. A similar distribution for $R_{min}$ is obtained at $\Delta P_c = 1$, showing a few more possible values of $R_{min}$, but still with a dominant probability around $R_{min} \approx 0.1$. Considering the distributions of $H_{1,void}$ and $H_{3,void}$, the multi-perforation design appears significantly effective in improving the performance of squeeze cementing, where the average values of $H_{1,void}$ and $H_{3,void}$ reach approximately 0.2 and 0.07 at $\Delta P_c = 0.1$, and 0.01 and 0.003 at $\Delta P_c = 1$, respectively. One remarkable finding is that the large probabilities of $H_{3,void}$ at $\Delta P_c = 1$ shift significantly toward small values of $H_{3,void}$ (i.e., smaller than $10^{-4}$), meaning that the 12-perforation scenario is very effective in reducing the leakage rate.

\begin{figure}
	\centering
	\includegraphics[width=\hsize]{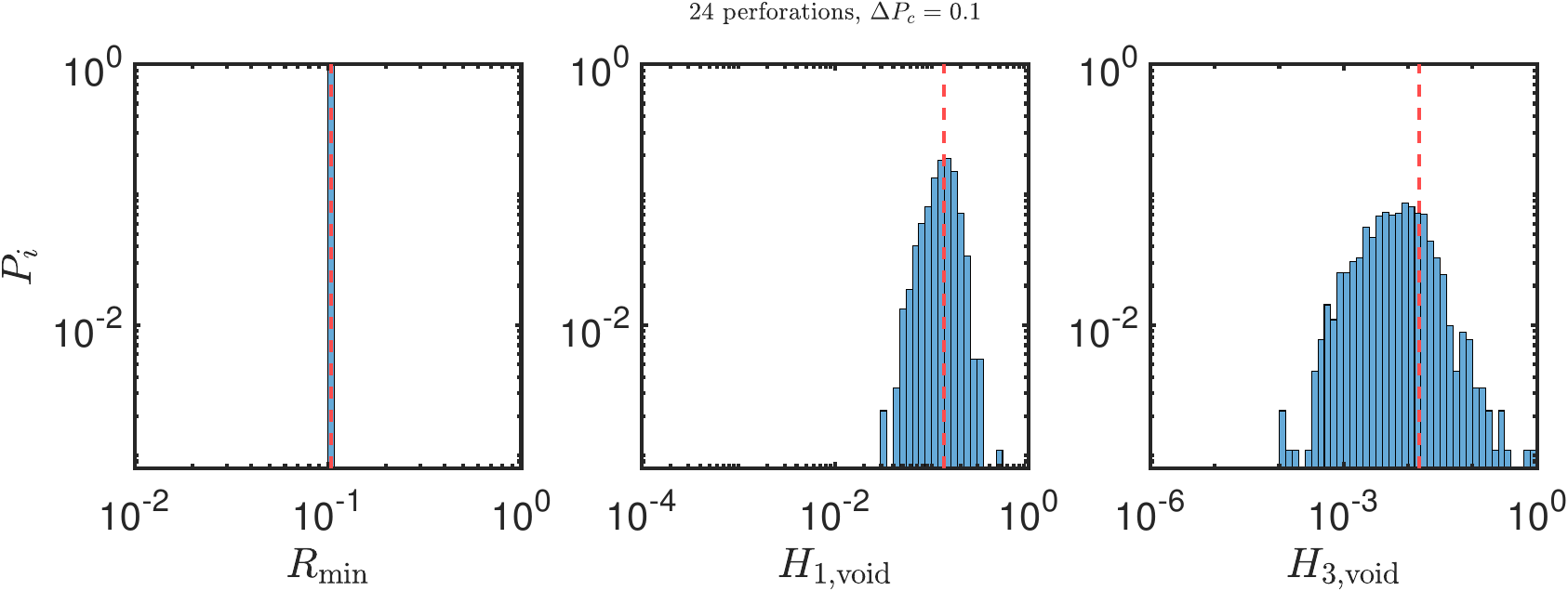}\vspace{0.2cm}
	\includegraphics[width=\hsize]{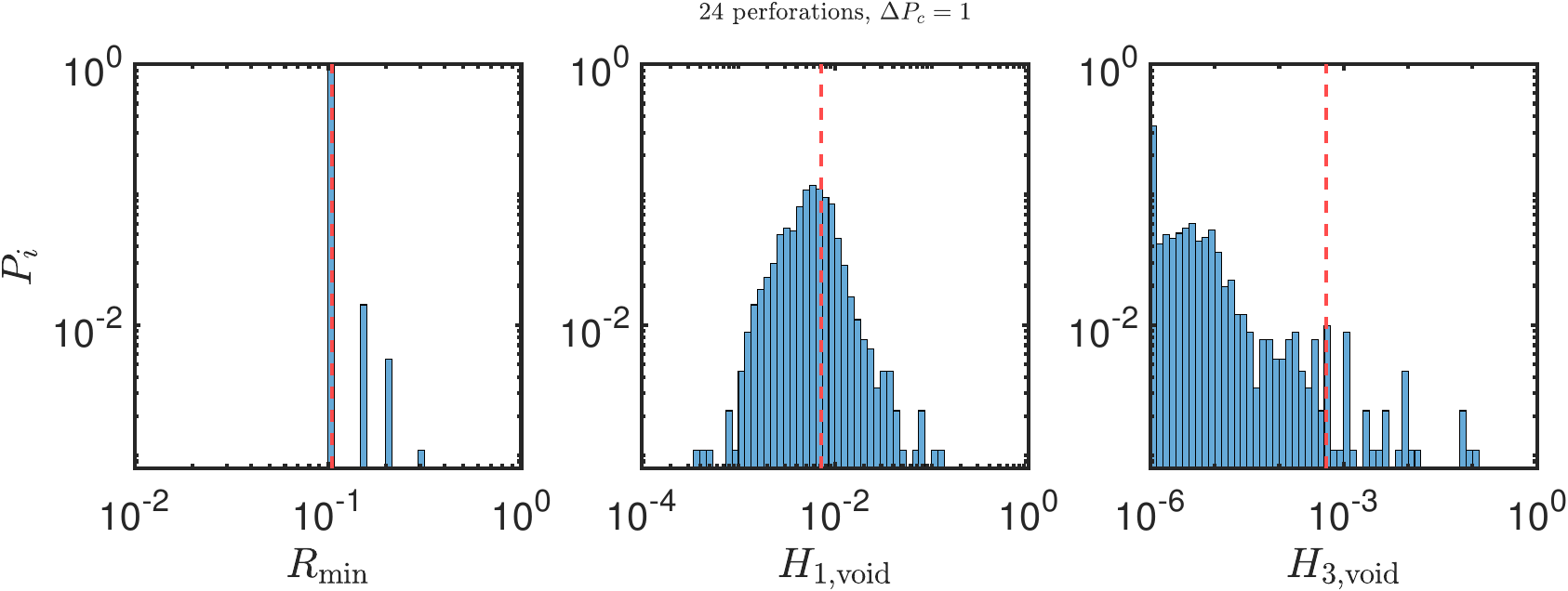}
	\caption{Probability of $R_{min}$, $H_{1,void}$ and $H_{3,void}$ calculated from the results for 910 geometries and the 24 perforations pattern scenario at $\Delta P_c=0.1$ and $\Delta P_c=1$.}
	\label{fig:24perf_probability}
\end{figure}

\begin{figure}
	\centering
	\includegraphics[width=\hsize]{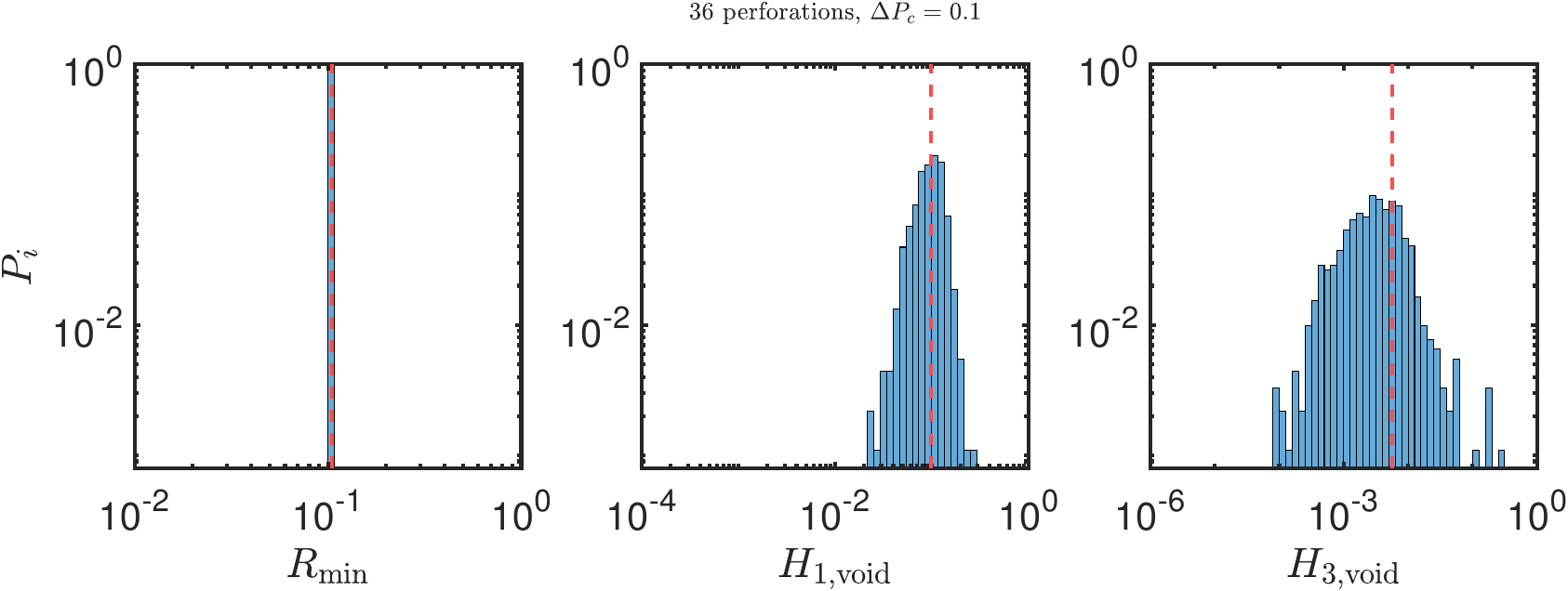}\vspace{0.2cm}
	\includegraphics[width=\hsize]{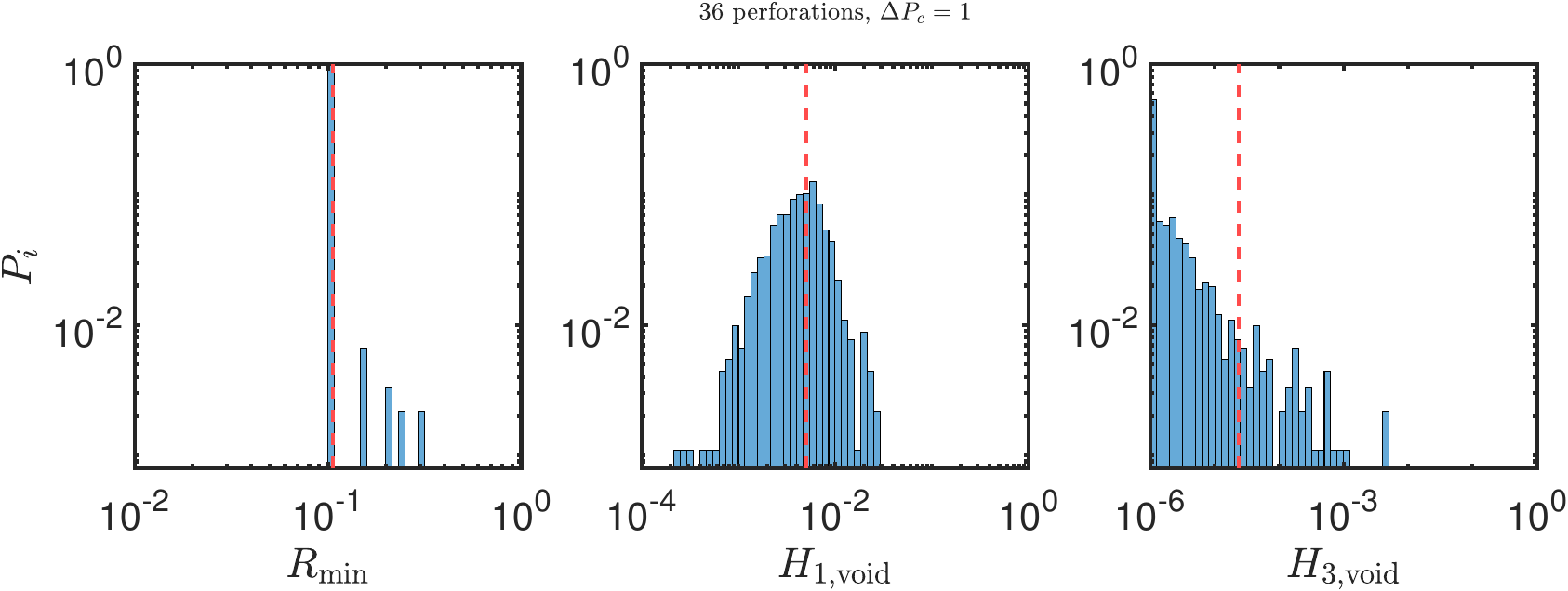}
	\caption{Probability of $R_{min}$, $H_{1,void}$ and $H_{3,void}$ calculated from the results for 910 geometries and the 36 perforations pattern scenario at $\Delta P_c=0.1$ and $\Delta P_c=1$.}
	\label{fig:36perf_probability}
\end{figure}

A similar study is conducted for the multi-perforation scenarios with 24 and 36 perforations, for which the distributions of $R_{min}$, $H_{1,void}$, and $H_{3,void}$ are plotted in \Cref{fig:24perf_probability} and \Cref{fig:36perf_probability}, respectively. The distribution of $R_{min}$ is almost unaffected, as it is controlled by those perforations that are located in regions with the thinnest gap, i.e.~for a multi-perforation pattern, the possibility of having a perforation in a thin region of the micro-annulus is very high. In addition, the distributions of $H_{1,void}$ and $H_{3,void}$ generally shift toward smaller values as the number of perforations increases. At $\Delta P_c = 0.1$, the average values of $H_{1,void}$ and $H_{3,void}$ reach approximately 0.14 and 0.02, respectively, for the case with 24 perforations, while they reach 0.1 and 0.007, respectively, for the case with 36 perforations. With an increase in the pressure difference, at $\Delta P_c = 1$, the average values of $H_{1,void}$ and $H_{3,void}$ reach approximately 0.007 and 0.0006, respectively, for the case with 24 perforations, while they reach 0.005 and 0.00003, respectively, for the case with 36 perforations.

These trends generally mean that increasing the number of perforations is very helpful and can remarkably improve the performance of the squeeze cementing operation. Even a multi-perforation scenario with a pressure difference one order of magnitude smaller can lead to remarkably more effective sealing when compared to a single-perforation design. As discussed earlier, the main uncertainty in the squeeze cementing operation is that we do not know the geometry of the micro-annulus and how it may change at different depths of the well or from well to well. Our current analysis implies that increasing the number of perforations could be a remedy for the geometrical uncertainties, since no matter what the geometry is, we can still effectively seal the micro-annulus. 

Therefore, as an industrial recommendation, we might conclude that the operator should use the highest possible injection pressure, which is usually limited by the equipment capacity and the fracture pressure, while having as many perforations as possible, as permitted by the design, to increase the likelihood of a successful and effective squeeze cementing operation. To bring the study back to more typical parameters, If we suppose a radius $\hat{R} =3''$, our square domain corresponds to $2\pi \hat{R} \approx 48$cm along the well. Typical spacing might be 12 or 18 SPF, i.e.~the density of our 24 perforation examples corresponds approximately to 18 SPF. For a smaller production casing or larger intermediate  casing, the 12 or 36 perforation cases, respectively, are representative. Depending on the operation specifics, the perforation interval might be longer than that here, e.g. $1-5$m, which would improve the sealing capability axially, over that of our square domain.

\section{Summary}
\label{sec:Sum}

In this work, a novel computational model is developed to predict squeeze cementing, in which cement slurry is pumped through a perforated section of the well to fill the micro-annulus formed around the casing. We demonstrate that this flow problem can be reduced to a simpler geodesic problem. We solve this geodesic problem by introducing a novel algorithm, the Directed Walk (DW). Using this algorithm, we identify the paths along which the pressure difference required to inject cement slurry from perforation $P$ to an arbitrary point $A$ within the domain is minimized.

The DW predictions of cement-slurry filling patterns are compared with CFD simulation results and with predictions from the Dijkstra's algorithm. We find broad agreement among the models, showing that for about 900 micro-annulus geometries the DW algorithm predicts the filled volume with a relative error of about $10\%$, which is acceptable and within the inherent uncertainty of the operation. The DW algorithm is first developed for a single-perforation scenario and then extended to the practical case of multiple perforations arranged in a helical pattern, as in typical squeeze-cementing operations.

The main advantage of the DW algorithm is its computational speed. The shortest paths between a single perforation and all points within the domains of $50 \times 50$, $100 \times 100$, and $150 \times 150$ meshes can be calculated in about 2, 8, and 25 seconds, respectively, using the DW algorithm. Given the need for extremely fast computations in squeeze cementing, enabling thousands of simulations to account for operational uncertainties, the DW algorithm represents a major step forward. Despite its very fast calculation speed relative to the previous CFD simulations, we believe the DW algorithm can be made even faster, perhaps by one to two orders of magnitude. This improvement is currently under development. In particular and importantly, it can generate thousands of predictions in a few minutes, providing statistically robust guidance for squeeze-cementing operations regarding the required injection pressure and the likely operational outcome and success rate.

After establishing the DW algorithm, we used it to predict the pressure maps, volume filled by the cement slurry, and other squeeze cementing metrics, such as $R_{min}$, $H_{1,void}$, and $H_{3,void}$, for both single-perforation and several multi-perforation scenarios. The ability to generate these metrics leads to further insights into actual behaviour in the microannular gap. Whether these metrics are all useful or not is less clear, e.g.~$R_{min}$ shows some peculiarities in the standard deviation values, as discussed earlier. Additionally, so far these metrics have not taken into account the directionality of the leakage flow along the well.

Our analysis shows that increasing the number of perforations generally improves the performance of squeeze cementing operations. In fact, having a sufficient number of perforations may lead to effective sealing of the micro-annulus even at a smaller injection pressures. However, our industrial recommendation is to keep the injection pressure as high as possible and use as many perforations as possible to mitigate geometrical uncertainties and increase the likelihood of operational success. These steps are of course well known already and used in industrial practice. The novel addition of this work is to give a viable computational method for quantifying these effects on industrial design/optimization timescales.

\ \\
{\bf{ACKNOWLEDGEMENTS}}

The authors gratefully acknowledge funding from the project: Towards Net-Zero Emissions: Mechanics, Processes and Materials to Support Risk-Based Well Decommissioning, jointly supported by the AUPRF Program from PTAC (AUPRF2022–000124) and by the Alliance Program from NSERC (ALLRP 577111–22). We also gratefully acknowledge funding from NSERC, Canada through discovery grant number RGPIN-2026-04384. HR gratefully acknowledges support from NSERC and the Government of Canada's Tri-agency through the Banting Postdoctoral Fellowship (Funding Reference No. BPF-204250). We also thank Dr. Mahdi Izadi for providing us with the CFD simulation data used in Figures 6 and 7.

\ \\
{\bf DECLARATION OF COMPETING INTEREST}

The authors declare that they have no known competing financial interests or personal relationships that could have appeared to influence the work reported in this paper.

\ \\
{\bf  DATA AVAILABILITY}

The data that support the findings of this study are available from the corresponding author upon reasonable request.

\ \\

\appendix
\section{Sensitivity analysis of the DW algorithm}
\label{sec:sensitivity}
\setcounter{figure}{0}
\setcounter{table}{0}
\setcounter{equation}{0}

\renewcommand{\thefigure}{\thesection.\arabic{figure}}
\renewcommand{\thetable}{\thesection.\arabic{table}}
\renewcommand{\theequation}{\thesection.\arabic{equation}}

\counterwithin{figure}{section}
\counterwithin{table}{section}
\numberwithin{equation}{section}

\begin{figure}
	\centering
	\includegraphics[width=0.49\hsize]{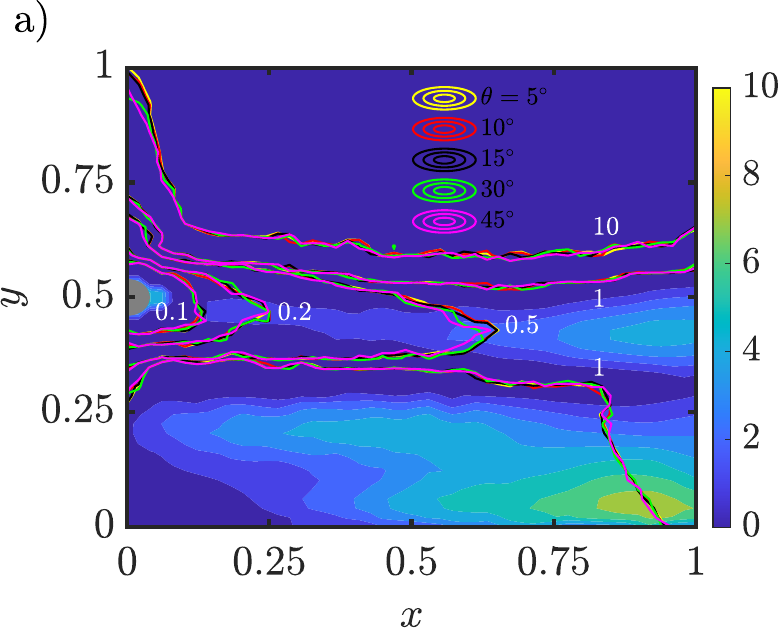}
	\includegraphics[width=0.49\hsize]{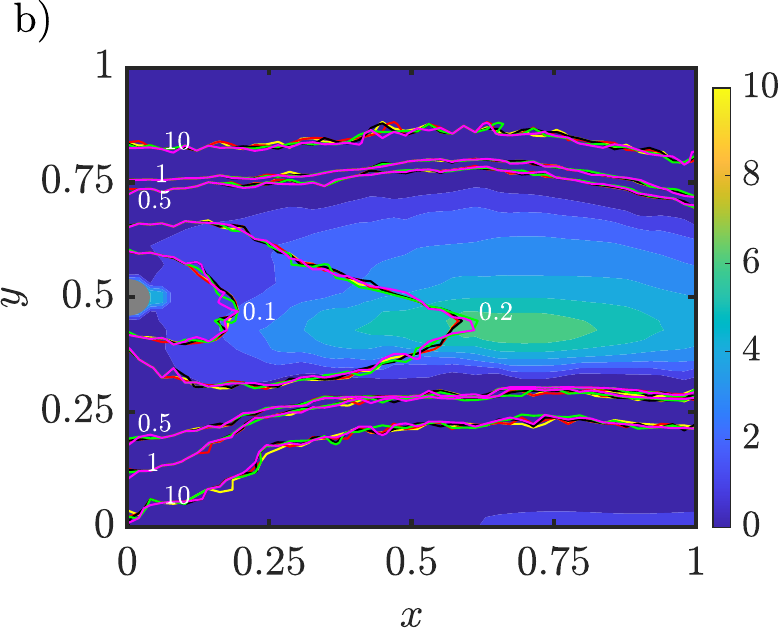}\\
	\includegraphics[width=0.49\hsize]{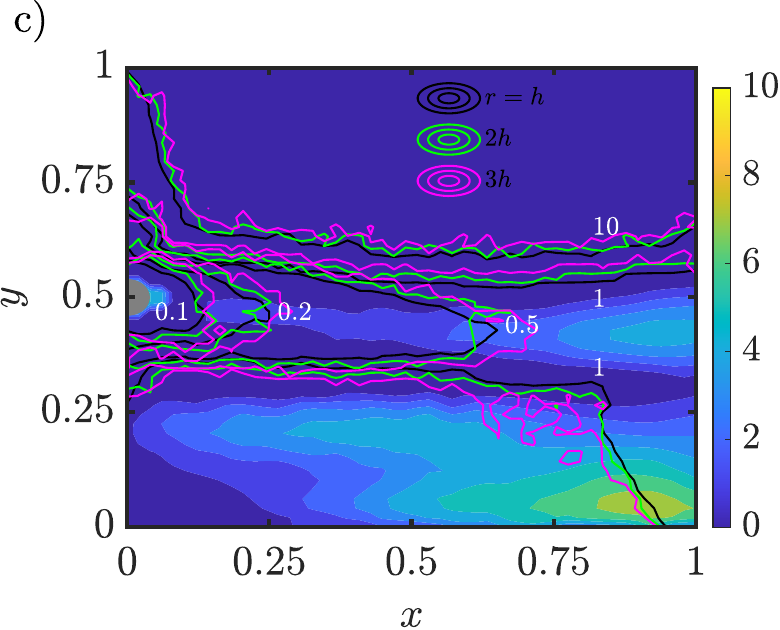}
	\includegraphics[width=0.49\hsize]{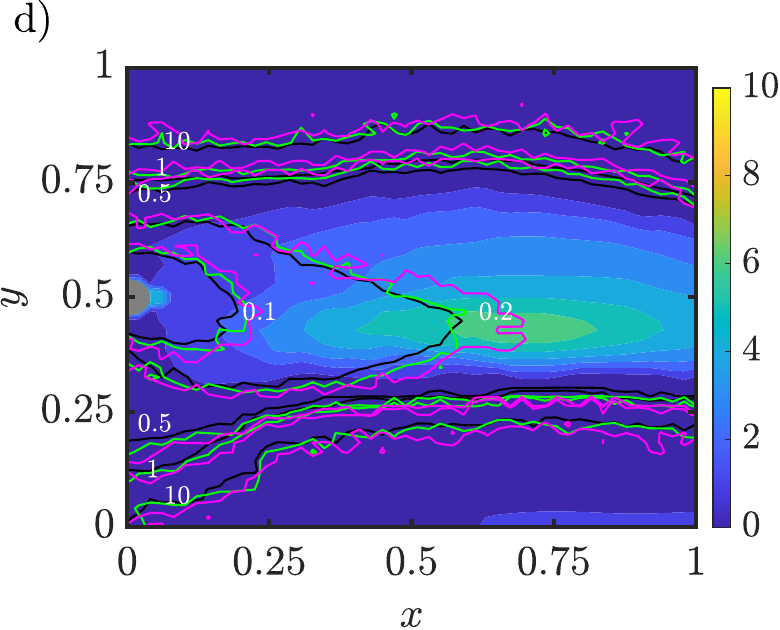}\\
	\includegraphics[width=0.49\hsize]{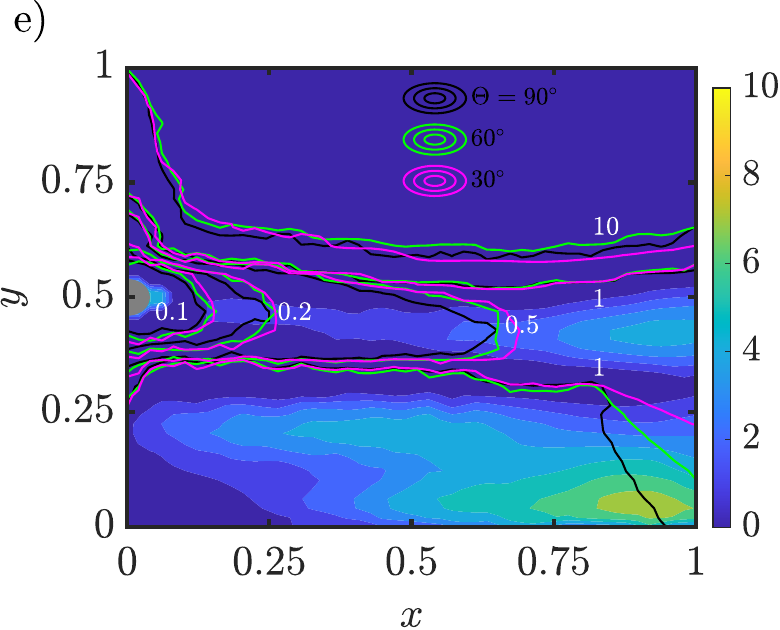}
	\includegraphics[width=0.49\hsize]{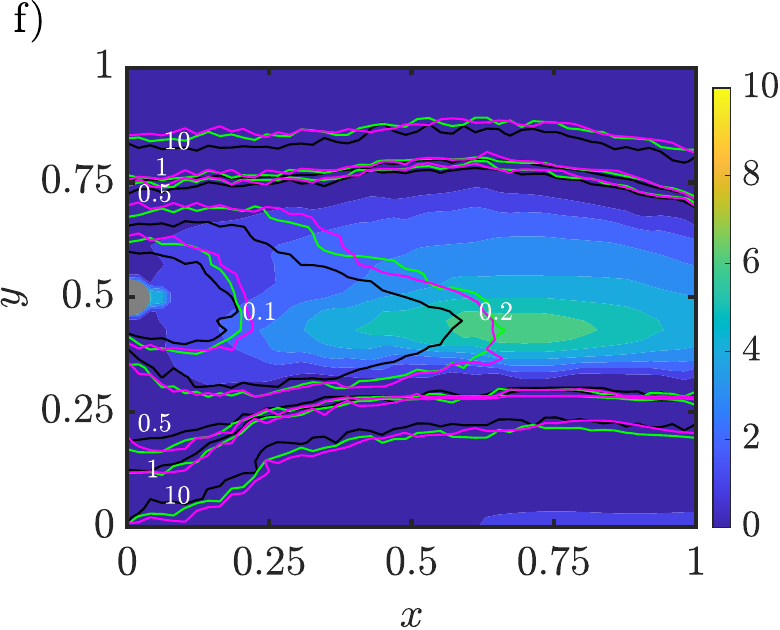}
	\caption{Effect of different parameters ($\theta,\,r$ and $\Theta$) on the performance of directed walk algorithm for two different geometries.}
	\label{fig:diff_theta_lim}
\end{figure}

In \Cref{fig:diff_theta_lim}, we evaluate the sensitivity of the DW algorithm to the view angle $\Theta$, the sub-view angle $\theta$, and the walk size $r$. Two micro-annulus geometries are used, as shown by the colormaps. In each panel, we plot contour lines for pressure differences $0.1$, $0.2$, $0.5$, $1$, and $10$.

In panels a and b, we evaluate the sensitivity of the DW algorithm to the sub-view angle $\theta$ and observe that the variation of the contour lines is minimal. However, the contour lines for smaller $\theta$ are generally smoother and better converged. Therefore, we choose $\theta=15^\circ$ as a trade-off between computational cost and accuracy.

In panels c and d, the effect of the walk size $r$ is evaluated, showing that smaller $r$ yields smoother results. Smaller $r$ should also be more accurate, since the distribution of $H$ is better resolved. Here, we use a walk size equal to the mesh size, $r=h$.

In panels e and f, we evaluate the effect of the view angle $\Theta$. For smaller $\Theta$, the walk becomes more directed towards the target point $A$, and the set of admissible paths becomes more limited. Conversely, a very large $\Theta$ provides a large degree of freedom, which may become non-physical for real flow systems where dynamical effects also exist; it also increases the computational cost. Therefore, we choose a moderate value $\Theta=90^\circ$ to maintain computational efficiency while retaining the required accuracy.

Finally, we note that for the selected set of parameters $\Theta=90^\circ$, $\theta=15^\circ$, and $r=h$, the DW algorithm provides fairly accurate predictions, as discussed in \S\ref{sec:single_perf}.

\bibliography{Ref}

@article{Izadi2026,
title = {Effects of microannulus geometry and slurry particle size on squeeze cementing effectiveness},
journal = {Geoenergy Science and Engineering},
volume = {257},
pages = {214262},
year = {2026},
author = {M. Izadi and I.A. Frigaard},
}

@article{Thaika2025,
  author  = {Thaika, M.A. and Hu, K. and Kuru, E.
             and Iremonger, S. and Li, H. and Lin, Z.
             and DeBruijn, G.},
  title   = {Investigation of Penetration and Plugging Performance
             of Cement Blends Used for Squeeze Cementing in
             Sub-150~{\(\mu\)m} Gaps},
  journal = {SPE Journal},
  year    = {2025},
  volume  = {30},
  number  = {12},
  pages   = {7481--7499},
}

@article{Binkley1958,
  author  = {Binkley, G. and Dumbauld, G. and Collins, R.},
  title   = {Factors affecting the rate of deposition of cement in unfractured perforations during squeeze-cementing operations},
  journal = {Trans.~AIME},
  year    = {1958},
  volume  = {213},
  pages   = {51--58}
}

@article{Wang2018,
  author  = {Wang, J. and Elsworth, D. and Denison, M.K.},
  title   = {Hydraulic Fracturing with Leakoff in a Pressure-Sensitive
             Dual Porosity Medium},
  journal = {International Journal of Rock Mechanics and Mining Sciences},
  year    = {2018},
  volume  = {107},
  pages   = {55--68},
}

@article{Izadi2021,
  title={Squeeze cementing: Invasion of a yield stress suspension into a pore},
  author={Izadi, M. and Frigaard, I.A.},
  journal={Journal of Non-Newtonian Fluid Mechanics},
  volume={298},
  pages={104681},
  year={2021},
  publisher={Elsevier}
}

@article{Rahmani2026,
title = {Stress field modeling in eccentric annular geometries},
journal = {Geomechanics for Energy and the Environment},
volume = {46},
pages = {100827},
year = {2026},
author = {Z. Rahmani and I.A. Frigaard and S. Malek},
}

@article{Stormont2018,
title = {Gas flow through cement-casing microannuli under varying stress conditions},
journal = {Geomechanics for Energy and the Environment},
volume = {13},
pages = {1-13},
year = {2018},
author = {J.C. Stormont and S.G. Fernandez and M.R. Taha and E.N. Matteo},
}

@article{ErnoSchmitz1996,
  author  = {Erno, B. and Schmitz, R. A.},
  title   = {Measurements of Soil Gas Migration Around Oil and Gas Wells
             in the {Lloydminster} Area},
  journal = {Journal of Canadian Petroleum Technology},
  year    = {1996},
  volume  = {35},
  number  = {7},
  pages   = {37--46},
}

@inproceedings{Cowan2007,
	title={Field study results improve squeeze-cementing success},
	author={Cowan, M.},
	booktitle={SPE Oklahoma City Oil and Gas Symposium/Production and Operations Symposium},
	pages={SPE--106765},
	year={2007},
	organization={SPE}
}

@article{Izadi2024,
	title={Risk-based analysis of squeeze cementing operations},
	author={Izadi, M. and Trudel, E. and Frigaard, I.A.},
	journal={Geoenergy Science and Engineering},
	volume={234},
	pages={212687},
	year={2024},
	publisher={Elsevier}
}

@phdthesis{Trudel2023-Thesis,
  title={Well leakage in Western {C}anada in the context of decommissioning},
  author={Trudel, Elizabeth},
  year={2023},
  school={University of British Columbia}
}

@article{Trudel2023,
	title={Modeling the effect of operational activity on wellbore integrity and wellbore leakage in {B}ritish {C}olumbia},
	author={Trudel, E. and Frigaard, I.A.},
	journal={Geoenergy Science and Engineering},
	volume={227},
	pages={211850},
	year={2023},
	publisher={Elsevier}
}

@article{Izadi2023,
	title={Squeeze cementing of micro-annuli: a visco-plastic invasion flow},
	author={Izadi, M. and Chaparian, E. and Trudel, E. and Frigaard, I.},
	journal={Journal of Non-Newtonian Fluid Mechanics},
	volume={319},
	pages={105070},
	year={2023},
	publisher={Elsevier}
}

@misc{Environment2023,
	title={National Inventory Report 1990--2021: Greenhouse Gas Sources and Sinks in {C}anada},
	author={Environment and Climate Change Canada},
	year={2023},
	publisher={Environment and Climate Change Canada Toronto, ON, Canada}
}

@techreport{Dusseault2014,
    title       = {Towards a Road Map for Mitigating the Rates and Occurrences of Long-Term Wellbore Leakage},
    author      = {Dusseault, Maurice B. and Jackson, Richard E. and MacDonald, Daniel},
    institution = {University of Waterloo and Geofirma Engineering Ltd.},
    address     = {Waterloo, ON, Canada},
    year        = {2014},
    month       = may
}

@article{Wisen2020,
	title={A portrait of wellbore leakage in northeastern {B}ritish {C}olumbia, {C}anada},
	author={Wisen, J. and Chesnaux, R. and Werring, J. and Wendling, G. and Baudron, P. and Barbecot, F.},
	journal={Proceedings of the National Academy of Sciences},
	volume={117},
	number={2},
	pages={913--922},
	year={2020},
	publisher={National Academy of Sciences}
}

@article{Atherton2017,
	title={Mobile measurement of methane emissions from natural gas developments in northeastern {B}ritish {C}olumbia, {C}anada},
	author={Atherton, E. and Risk, D. and Foug{\`e}re, C. and Lavoie, M. and Marshall, A. and Werring, J. and Williams, J.P. and Minions, C.},
	journal={Atmospheric Chemistry and Physics},
	volume={17},
	number={20},
	pages={12405--12420},
	year={2017},
	publisher={Copernicus GmbH}
}

@article{Trudel2019,
	title={Plug and abandonment practices and trends: A {B}ritish {C}olumbia perspective},
	author={Trudel, E. and Bizhani, M. and Zare, M. and Frigaard, I.A.},
	journal={Journal of Petroleum Science and Engineering},
	volume={183},
	pages={106417},
	year={2019},
	publisher={Elsevier}
}

@article{Maleki2017,
  title={Primary cementing of oil and gas wells in turbulent and mixed regimes},
  author={Maleki, A. and Frigaard, I.},
  journal={Journal of Engineering Mathematics},
  volume={107},
  pages={201--230},
  year={2017},
  publisher={Springer}
}

@article{Bittleston2002,
  title={Mud removal and cement placement during primary cementing of an oil well--Laminar non-{N}ewtonian displacements in an eccentric annular {H}ele-{S}haw cell},
  author={Bittleston, S.H. and Ferguson, J. and Frigaard, I.A.},
  journal={Journal of Engineering Mathematics},
  volume={43},
  pages={229--253},
  year={2002},
  publisher={Springer}
}

@article{Pelipenko2004a,
  title={Mud removal and cement placement during primary cementing of an oil well--Part 2; steady-state displacements},
  author={Pelipenko, S. and Frigaard, I.A.},
  journal={journal of Engineering Mathematics},
  volume={48},
  pages={1--26},
  year={2004},
  publisher={Springer}
}

@article{Pelipenko2004b,
  title={Two-dimensional computational simulation of eccentric annular cementing displacements},
  author={Pelipenko, S. and Frigaard, I.A.},
  journal={IMA Journal of Applied Mathematics},
  volume={69},
  number={6},
  pages={557--583},
  year={2004},
  publisher={Oxford University Press}
}

\end{document}